\documentclass[12pt]{article}

\usepackage[english]{babel}
\usepackage{amsmath, amsfonts, amssymb, amsthm, mathtools, bm}
\usepackage{icomma}
\usepackage{natbib}
\usepackage[usenames, dvipsnames, svgnames, table, rgb]{xcolor}
\definecolor{BlueBottle}{RGB}{0, 130, 255}
\usepackage{booktabs}
\usepackage{graphicx}
\graphicspath{{source/}{source/Figures/}}
\usepackage{multirow}
\usepackage{enumerate}

\newcommand{\MMR}{\mathrm{MMR}}
\newcommand{\R}{\mathbb{R}}
\newcommand{\I}{\mathcal{I}}
\newcommand{\E}{\mathbb{E}}
\renewcommand{\Pr}{\mathbb{P}}

\newcommand{\Cov}{\mathbb{C}ov}

\numberwithin{equation}{section}

\usepackage{thmtools}

\usepackage[hyperfootnotes=false]{hyperref}

\theoremstyle{definition}

\theoremstyle{plain}
\newtheorem{theorem}{Theorem}[section]

\newtheorem{assumption}{Assumption}[section]
\newtheorem{proposition}{Proposition}[section]
\newtheorem{lemma}{Lemma}[section]

\theoremstyle{definition}

\newtheorem{example}{Example}[section]

\newtheorem{algorithm}{Algorithm}[section]

\DeclareMathOperator*{\argmin}{argmin}

\usepackage{geometry}
\usepackage{setspace}
\hypersetup{
    pdftitle={Point Estimation for Sensitivity Families},
    pdfauthor={Vira Semenova},
    colorlinks=true,
    linkcolor=BlueBottle,
    citecolor=BlueBottle,
    urlcolor=BlueBottle
}

\title{Point Estimation for Sensitivity Families}
\author{Vira Semenova\thanks{Department of Economics, UC Berkeley; \texttt{semenovavira@gmail.com}.}}
\date{December 17, 2026}

\begin{document}
\maketitle
\begin{abstract}
A sensitivity family records the identified interval for a scalar parameter
at each permitted departure from an identifying assumption. We study point
reports from such families, allowing the benchmark to be
point-identified or partially identified. For squared-error point reporting,
we propose population minimax regret relative to an oracle who knows the
sensitivity budget but still faces the uncertainty within its interval.
The resulting point report uses both the midpoint and the width of each
interval. When midpoints vary, it is a weighted average of two binding
midpoints; the same budgets support a least-favorable prior. A one-sided linear family
starting from a point-identified benchmark yields a three-quarter rule,
and a clipped linear family gives a closed-form
extension with estimated bounds. A potential-outcomes framework, set out in an appendix, constructs
the sensitivity curves from observable compatibility and a restriction on
the share of violating response types. We apply the report to juvenile sentencing
and to the effect of fertility on maternal labor supply.
\end{abstract}
\clearpage
\clearpage
\section{Sensitivity Families and Population Regret}\label{sec:framework}

We first define a sensitivity family and give examples with a point-identified and a partially identified benchmark. We then introduce squared-error point reporting and population regret, and show that two binding budgets determine the optimal report and a least-favorable prior. The last part defines the plug-in report computed from estimated bounds.

Let $\beta\in\R$ be a scalar causal parameter and let $P$ denote the distribution of observed data $W$. We maintain a collection of restrictions and relax one benchmark identifying assumption. The sensitivity budget $\varepsilon\geq0$ is the largest departure from that assumption that the researcher allows. At $\varepsilon=0$ she maintains the benchmark; increasing $\varepsilon$ admits more latent structures compatible with the same observed law $P$. The data need not determine which departure is substantively credible. We study the resulting reporting problem first with $P$ known and later estimate the bounds from a sample.

For a fixed $P$, the \emph{sensitivity family} is
\begin{equation}
 \bigl\{\I(P,\varepsilon):\varepsilon\in[0,\varepsilon_{\max}]\bigr\},
 \qquad
 \I(P,\varepsilon)=[\beta_L(P,\varepsilon),\beta_U(P,\varepsilon)].
 \label{eq:family}
\end{equation}
Each interval contains the parameter values compatible with the observed law and the restrictions maintained at that budget. The cap $\varepsilon_{\max}$ specifies the range of departures under consideration; in our applications it is the smallest budget that fully relaxes the restriction being examined. All other maintained restrictions continue to apply. Write $[\beta_L(P),\beta_U(P)]=\I(P,\varepsilon_{\max})$ for the terminal interval.

The following assumption describes the families used in the reporting analysis.
\phantomsection\label{sec:family}
\begin{assumption}[Sensitivity family]\label{ass:family}
For fixed $P$, $0<\varepsilon_{\max}<\infty$. The intervals $\I(P,\varepsilon)$ are nonempty, have finite continuous endpoints, and satisfy
$\I(P,\varepsilon)\subseteq\I(P,\varepsilon')$ whenever $\varepsilon\leq\varepsilon'$.
\end{assumption}
The benchmark is required to be compatible with the data, but it need not point-identify $\beta$. Define the midpoint and width by
\begin{equation}
 m(P,\varepsilon)=\frac{\beta_L(P,\varepsilon)+\beta_U(P,\varepsilon)}2,
 \qquad
 \Delta(P,\varepsilon)=\beta_U(P,\varepsilon)-\beta_L(P,\varepsilon).
 \label{eq:midpoint}
\end{equation}
When $\Delta(P,0)=0$, we denote the benchmark value by $\beta(P)=m(P,0)$. When $\Delta(P,0)>0$, $m(P,0)$ is the center of the benchmark interval. If a model is refuted at small budgets, the reporting analysis must start on a specified nonempty feasible budget range. When no ambiguity arises, we suppress the fixed argument $P$.

\begin{example}[A point-identified benchmark]\label{ex:family_point}
Let $Z$ be a binary instrument and $D$ a binary treatment. Under instrument exogeneity, write $s_z=P(D=1\mid Z=z)$ and suppose $0<s_0<s_1<1$. The complier share is the first stage $s_1-s_0$ plus the defier share. Using the treatment shares as the observed information and allowing a defier share of at most $\varepsilon$ gives the sharp family
\[
 \I(P,\varepsilon)=[s_1-s_0,\ s_1-s_0+\varepsilon],
 \qquad
 0\leq\varepsilon\leq\min\{s_0,1-s_1\}.
\]
Thus $\Delta(P,0)=0$. Section~\ref{sec:illustration} develops this example. Compatibility with additional observed outcome distributions can further restrict the family, as in Appendix~\ref{sec:duality}.
\end{example}

\begin{example}[A partially identified benchmark]\label{ex:family_partial}
Consider randomized treatment $Z$ with selection indicators $S(0),S(1)$ and a bounded outcome observed only when $S(Z)=1$. Under the monotone-selection benchmark $S(1)\geq S(0)$, let $0<s_0<s_1$ be the selection probabilities and let $Q_1$ be the quantile function of the treated-selected outcome distribution. The always-selected share is $s_0$, but its members are not identified within the treated-selected group. For $\beta=E[Y(1)\mid S(0)=S(1)=1]$, the trimming bounds of \citet{Lee2009} are
\begin{equation}
 \I(P,0)=
 \left[
 \frac{s_1}{s_0}\int_0^{s_0/s_1}Q_1(v)\,dv,\quad
 \frac{s_1}{s_0}\int_{1-s_0/s_1}^1Q_1(v)\,dv
 \right].
 \label{eq:lee_benchmark_family}
\end{equation}
This interval has positive width when the treated-selected outcome distribution is nondegenerate. Replacing monotonicity by
$P\{S(0)=1,S(1)=0\}\leq\varepsilon$ generates a nested sensitivity family starting from this interval, on budgets for which the always-selected share is bounded away from zero. Appendix~\ref{sec:case_lee} gives the corresponding latent-law construction and the bounds for its unnormalized numerator.
\end{example}

Our point-estimation objective is to report one value $\theta$ of $\beta$. Following the accuracy criterion discussed by \citet[Section~1.1]{LehmannCasella1998}, we use the symmetric squared-error loss
$\phi(\beta-\theta)=(\beta-\theta)^2$. The report is intended to summarize the parameter without specifying its eventual policy use. In this population problem there is no expectation over repeated samples: $P$, the sensitivity family, and the report are treated as fixed.

If the permitted budget is $\varepsilon_0$, the worst-case loss of $\theta$ is
\phantomsection\label{sec:decision}
\begin{equation}
 L_P(\theta;\varepsilon_0)
 =\max_{\beta\in\I(P,\varepsilon_0)}(\beta-\theta)^2
 =\left\{\frac{\Delta(P,\varepsilon_0)}2+
       |\theta-m(P,\varepsilon_0)|\right\}^{2}.
 \label{eq:poploss}
\end{equation}
The maximum is attained at the endpoint farther from $\theta$. An oracle who knows $\varepsilon_0$, but not the value of $\beta$ inside its interval, therefore reports $m(P,\varepsilon_0)$. Her minimum worst-case loss is
\[
 L_P^*(\varepsilon_0)
 :=\min_{\theta\in\Theta_P}L_P(\theta;\varepsilon_0)
 =\left\{\frac{\Delta(P,\varepsilon_0)}2\right\}^{2},
 \qquad
 \Theta_P=[\beta_L(P),\beta_U(P)].
\]
This loss can be positive even at the benchmark.

Population regret compares the common report with this budget-specific oracle:
\begin{align}
 R_P(\theta;\varepsilon_0)
 &:=L_P(\theta;\varepsilon_0)-L_P^*(\varepsilon_0)\\
 &=|\theta-m(P,\varepsilon_0)|
   \bigl\{|\theta-m(P,\varepsilon_0)|+\Delta(P,\varepsilon_0)\bigr\}
 \geq0.
 \label{eq:regret}
\end{align}
The oracle minimizes the same worst-case loss over the same report space, so regret is nonnegative by construction. It is zero exactly at her midpoint. A positive benchmark width changes the oracle's unavoidable loss and the numerical regret, while leaving this comparison well-defined.

The minimax-regret report minimizes the largest regret over the sensitivity family:
\phantomsection\label{sec:mmr}
\begin{equation}
 \begin{aligned}
 F_P(\theta)&:=\max_{\varepsilon_0\in[0,\varepsilon_{\max}]}
                 R_P(\theta;\varepsilon_0),\\
 \theta^{\MMR}(P)&\in\argmin_{\theta\in\Theta_P}F_P(\theta),
 \qquad
 V^{\MMR}(P):=\min_{\theta\in\Theta_P}F_P(\theta).
 \end{aligned}
 \label{eq:mmr}
\end{equation}
The value $V^{\MMR}(P)$ is the smallest worst-case cost of not knowing the budget. Minimizing worst-case loss without subtracting the oracle loss would instead select the midpoint of the terminal interval, because the family is nested.

A prior $\pi$ on budgets gives the alternative criterion
$\int R_P(\theta;\varepsilon)\,\pi(d\varepsilon)$. Its minimum
\begin{equation}
 \operatorname{EVPI}_P(\pi)
 :=\min_{\theta\in\Theta_P}\int R_P(\theta;\varepsilon)\,\pi(d\varepsilon)
 \label{eq:general_evpi}
\end{equation}
is the value of perfectly learning the budget under that prior. A least-favorable prior maximizes this value over probability distributions on $[0,\varepsilon_{\max}]$. The prior concerns the permitted budget; the target within each interval is still evaluated by worst-case loss.

To relate the scalar report to the original family, define its supporting budgets by
\begin{equation}
 \mathcal E_{\mathrm{point}}(P)
 :=\{\varepsilon\in[0,\varepsilon_{\max}]:
                  m(P,\varepsilon)=\theta^{\MMR}(P)\}.
 \label{eq:point_budget}
\end{equation}
We use $\varepsilon^{\MMR}$ for an element of this set. It expresses the point report as the midpoint of an existing sensitivity interval; it does not estimate the realized violation or establish the credibility of that budget.

\begin{proposition}[The population point report]\label{prop:general_loss}
Under Assumption~\ref{ass:family}:
\begin{enumerate}
\item[(i)] The squared-error minimax-regret report is unique, lies between the smallest and largest sensitivity midpoints, and $\mathcal E_{\mathrm{point}}(P)$ is nonempty.
\item[(ii)] If the intervals are symmetric about a common $c(P)$, then
$\theta^{\MMR}(P)=c(P)$ and $V^{\MMR}(P)=0$. The same report uniquely minimizes expected regret under every prior or posterior on budgets, and every prior is least favorable.
\item[(iii)] If the sensitivity midpoints are not all equal, then $V^{\MMR}(P)>0$.
\end{enumerate}
\end{proposition}
\noindent\emph{Proof.} See Appendix~\ref{app:general_loss}.

The proposition separates changes in interval width from changes in the preferred point report. A symmetric family can have informative, varying widths and a unique point report that never moves. Its supporting budget is then nonunique. With directional movement, the full sensitivity family can improve on the benchmark midpoint:
\begin{equation}
 \mathcal G(P):=F_P(m(P,0))-V^{\MMR}(P)\geq0,
 \qquad
 \mathcal G(P)>0
 \ \Longleftrightarrow\
 \theta^{\MMR}(P)\neq m(P,0).
 \label{eq:gain}
\end{equation}
For a point-identified benchmark, $m(P,0)=\beta(P)$. The common-center conclusion also holds for every even strictly convex error loss; Appendix~\ref{app:general_loss_extension} gives the argument.

\phantomsection\label{sec:weighted}
For squared-error regret, the minimax report has a weighted-average representation determined by two binding budgets. Call a budget $\varepsilon$ \emph{binding} if
\[
 R_P(\theta^{\MMR}(P);\varepsilon)=V^{\MMR}(P).
\]
For any pair whose midpoints straddle the report, write
\[
 m^-=m(P,\varepsilon^-)<\theta^{\MMR}(P)<m(P,\varepsilon^+)=m^+,
 \qquad \Delta^\pm=\Delta(P,\varepsilon^\pm),
\]
and let $d=m^+-m^->0$. The superscripts order the midpoints; the budgets themselves need not be ordered. Define the report weight
\begin{equation}\label{eq:two_state_alpha}
 \alpha=\frac{d+\Delta^+}{2d+\Delta^-+\Delta^+}
\end{equation}
and the prior probabilities
\begin{equation}\label{eq:lf_weights}
 \omega_-=
 \frac{2\{m^+-\theta^{\MMR}(P)\}+\Delta^+}
      {2d+\Delta^-+\Delta^+},
 \qquad \omega_+=1-\omega_-.
\end{equation}
Let $\omega^*$ assign probabilities $\omega_-$ and $\omega_+$ to these two budgets.

\begin{proposition}[Two binding sensitivity budgets]\label{prop:two_state}
Under Assumption~\ref{ass:family}, if $m(P,\cdot)$ is nonconstant, there exist two binding budgets with $m^-<\theta^{\MMR}(P)<m^+$ such that:
\begin{enumerate}
\item[(i)] The report is
\begin{equation}\label{eq:two_state_weights}
 \theta^{\MMR}(P)=(1-\alpha)m^-+\alpha m^+,
 \qquad 0<\alpha<1.
\end{equation}
\item[(ii)] The two-budget prior $\omega^*$ is least favorable, has $0<\omega_-,\omega_+<1$, and satisfies
\begin{equation}\label{eq:two_state_value}
 \operatorname{EVPI}_P(\omega^*)
 =\max_\pi\operatorname{EVPI}_P(\pi)
 =V^{\MMR}(P).
\end{equation}
\end{enumerate}
\end{proposition}
\noindent\emph{Proof.} See Appendix~\ref{app:two_state}.

At the optimal report the two budgets have equal regret:
\begin{equation}\label{eq:two_state_equal_regret}
 \begin{aligned}
 &\{\theta^{\MMR}(P)-m^-\}
       \{\theta^{\MMR}(P)-m^-+\Delta^-\}\\
 &\qquad=\{m^+-\theta^{\MMR}(P)\}
       \{m^+-\theta^{\MMR}(P)+\Delta^+\}
 =V^{\MMR}(P).
 \end{aligned}
\end{equation}
Solving this equality gives \eqref{eq:two_state_alpha} and \eqref{eq:two_state_weights}. Thus, once a binding pair has been found, the continuum of bounds enters the point report through four quantities: $m^-$, $m^+$, $\Delta^-$, and $\Delta^+$. Finding the pair can require the whole sensitivity family. The pair can be nonunique even though the report is unique. The result permits a positive benchmark width and a nonlinear midpoint path.

The probability weights in \eqref{eq:lf_weights} instead balance the marginal regrets of moving the report. They make $\theta^{\MMR}(P)$ the Bayes report under $\omega^*$ and attain the minimax value. The report weight $\alpha$ and the prior probability $\omega_+$ need not coincide. This use of a least-favorable prior parallels the minimax construction in \citet[Appendix~D.1]{ArmstrongKlineSun2025}; the state space and population-regret criterion here are different.

For the one-sided family $\I(\varepsilon)=[c,c+\varepsilon]$, $0\leq\varepsilon\leq\varepsilon_{\max}$, the binding budgets are $0$ and $\varepsilon_{\max}$. Their midpoint gap is $d=\varepsilon_{\max}/2$, and their widths are $\Delta^-=0$ and $\Delta^+=\varepsilon_{\max}$. Consequently,
\begin{equation}\label{eq:two_state_one_sided}
 \alpha=\frac34,\qquad
 \theta^{\MMR}=c+\frac38\varepsilon_{\max},\qquad
 (\omega_-,\omega_+)=\left(\frac58,\frac38\right).
\end{equation}
Section~\ref{sec:illustration} derives the corresponding tolerance $\varepsilon^{\MMR}=3\varepsilon_{\max}/4$ directly. Section~\ref{sec:ae_empirical} applies the same representation to the nonlinear LATE sensitivity family.

The population report is estimated by its sample analogue. Suppose the data comprise an i.i.d.\ sample $W_1,\ldots,W_n$ from $P$. Let $\widehat\beta_L(t)$ and $\widehat\beta_U(t)$ estimate the endpoint curves, and define their midpoint by
\[
 \widehat m(t):=\frac{\widehat\beta_L(t)+\widehat\beta_U(t)}2.
\]
Write $\widehat\Delta(t)=\widehat\beta_U(t)-\widehat\beta_L(t)$ and
$\widehat\Theta_n=[\widehat\beta_L(\varepsilon_{\max}),\widehat\beta_U(\varepsilon_{\max})]$.
The plug-in report is defined by
\begin{equation}\label{eq:plugin_objective}
\begin{aligned}
 \widehat R_n(\theta;t)
   &:=|\theta-\widehat m(t)|\{\,|\theta-\widehat m(t)|+\widehat\Delta(t)\},\\
 \widehat F_n(\theta)
   &:=\sup_{t\in[0,\varepsilon_{\max}]}\widehat R_n(\theta;t),\qquad
 \widehat\theta^{\MMR}\in\argmin_{\theta\in\widehat\Theta_n}\widehat F_n(\theta).
\end{aligned}
\end{equation}
The supremum allows estimated endpoint curves with jumps.
\section{A Simple Illustration}\label{sec:illustration}

We illustrate the framework of Section~\ref{sec:framework} in the design of \citet{AngristEvans1998}. The instrument
$Z=\mathbf 1\{\text{same sex}\}$ indicates that a mother's first two children are of the same sex, and
the treatment $D=\mathbf 1\{\text{more than two children}\}$ that she has a third child. Angrist and
Evans study the local average treatment effect of fertility on labor supply. To keep the arithmetic
transparent, this section takes as its target the denominator of that effect, the \emph{complier
share} $\pi_c$: the share of mothers whom a same-sex sibship induces to have a third child.

Monotonicity requires that a same-sex sibship never discourages a third birth. Two mechanisms can
break it. The first is preferences. Most parents who care about the sex mix want at least one child of
each sex, and for them a same-sex sibship encourages a third birth. Some parents instead prefer children
of one sex. For a couple that would like its children to be all boys or all girls, a mixed pair leaves
the wish unmet, while two children of the same sex fulfil it, and this couple stops
\citep{dechaisemartin2017tolerating}.

The second mechanism is cost. \citet{rosenzweig2000natural} point out that children of the same sex are
cheaper to raise than children of different sexes: they can share a bedroom, and clothing passes from
the older to the younger. This cost difference bears on the third birth. Parents with a son and a
daughter know that a third child, whatever its sex, will have an older sibling of the same sex to share
with. Parents with two sons can count on that saving only if the third child is another son, which
happens half the time; a daughter needs her own room and her own clothes. The expected cost of a third
child is therefore lower after a mixed pair than after a same-sex pair. A family for whom this cost is
decisive goes on to a third birth after a son and a daughter and stops after two sons or two daughters.
Such a family is a defier.\footnote{\citet{rosenzweig2000natural} use the cost difference to question
the exclusion restriction: if a same-sex sibship lowers the cost of the first two children, it can
change the mother's labor supply directly. We maintain exclusion throughout and take from their
argument only its implication for the third birth.}

Neither mechanism can be ruled out by the data, so defiers are possible, and the question is how far to
guard against them.

Section~\ref{sec:ae_empirical} describes our sample from their 1980 Census extract: $n=364{,}299$
married women aged $21$--$35$ with at least two children. Its first stage is
\[
   s_1=\Pr(D=1\mid Z=1)=0.4225,\qquad s_0=\Pr(D=1\mid Z=0)=0.3616 .
\]
The first stage equals the complier share minus the defier share. Under monotonicity there are no
defiers, and the complier share is $\pi^*=s_1-s_0=0.061$. If instead a share $\varepsilon_0$ of mothers
are defiers, the complier share is $\pi^*+\varepsilon_0$. The first stage bounds the defier share by
\[
   \varepsilon_{\max}=\min\{s_0,\,1-s_1\}=0.3616
\]
\citep[eq.~12]{dechaisemartin2017tolerating} and says nothing more about it. A researcher who tolerates
a defier share of at most $\varepsilon$ therefore learns that the complier share lies in
\begin{equation}\label{eq:ill_set}
   \mathcal I(\varepsilon)=[\pi^*,\ \pi^*+\varepsilon],\qquad \varepsilon\in[0,\varepsilon_{\max}] .
\end{equation}
The set expands in one direction only: its lower endpoint stays at $\pi^*$ for every $\varepsilon$. This is the sharp sensitivity family using only the observed treatment shares $s_0$ and $s_1$. Requiring compatibility with the observed outcome--treatment cells can force a positive minimum defier share and exclude smaller budgets. The illustration uses the first stage only.

\paragraph{Loss and regret.} For this family, the midpoint and width are
\begin{equation}\label{eq:ill_report}
   m(\varepsilon)=\pi^*+\tfrac{\varepsilon}{2},\qquad \Delta(\varepsilon)=\varepsilon .
\end{equation}
Let $\varepsilon_0$ index an allowed upper bound on the defier share, so that the
complier share can be any point of $\mathcal I(\varepsilon_0)$. This is not the claim that the
realized share of defiers equals $\varepsilon_0$. The worst-case squared-error loss of the
tolerance $\varepsilon$ is the squared distance from its report to the farther endpoint of that set,
\begin{equation}\label{eq:ill_loss}
   L(\varepsilon;\varepsilon_0)
   =\max\Bigl\{\bigl(\tfrac{\varepsilon}{2}\bigr)^2,\ \bigl(\varepsilon_0-\tfrac{\varepsilon}{2}\bigr)^2\Bigr\}.
\end{equation}
The first term is the distance to the lower endpoint $\pi^*$, the loss from being too cautious. The
second is the distance to the upper endpoint $\pi^*+\varepsilon_0$, the loss from being too confident.
The oracle reports $m(\varepsilon_0)$ and incurs $L^*(\varepsilon_0)=(\varepsilon_0/2)^2$, and regret
is $R(\varepsilon;\varepsilon_0)=L(\varepsilon;\varepsilon_0)-L^*(\varepsilon_0)$. This is the criterion of Section~\ref{sec:framework} applied to the family \eqref{eq:ill_set}.

\paragraph{The minimax-regret tolerance.} For a given tolerance $\varepsilon$, regret is zero at $\varepsilon_0=\varepsilon$, where the report
is the oracle's. It rises as the state moves away from $\varepsilon$ in either direction, so it is
largest at one of the two extreme states. If monotonicity holds, $\varepsilon_0=0$, the oracle incurs
no loss and the whole loss of the report is regret,
\begin{equation}\label{eq:ill_low}
   R(\varepsilon;0)=\tfrac14\varepsilon^2 .
\end{equation}
If the permitted defier share can reach its cap, $\varepsilon_0=\varepsilon_{\max}$,
\begin{equation}\label{eq:ill_high}
   R(\varepsilon;\varepsilon_{\max})=\bigl(\varepsilon_{\max}-\tfrac{\varepsilon}{2}\bigr)^2-\bigl(\tfrac{\varepsilon_{\max}}{2}\bigr)^2
   =\tfrac34\varepsilon_{\max}^2-\varepsilon_{\max}\varepsilon+\tfrac14\varepsilon^2 .
\end{equation}
The first regret rises with the tolerance and the second falls, so the largest of the two is smallest
where they are equal. The term $\varepsilon^2/4$ cancels, and
\begin{equation}\label{eq:ill_mmr}
   \varepsilon^{\MMR}=\tfrac34\,\varepsilon_{\max}=0.271,
   \qquad
   \theta^{\MMR}:=m(\varepsilon^{\MMR})=\pi^*+\tfrac38\,\varepsilon_{\max}=0.197 .
\end{equation}
The minimax-regret report equals the midpoint at a defier budget of about $27\%$ and is about three times the benchmark report. The criterion itself compares all budgets up to $\varepsilon_{\max}$; the supporting budget is not an estimate of the realized defier share.

\begin{table}[t]
\centering
\begin{tabular}{lcccc}
\toprule
Rule & Tolerance $\varepsilon$ & Report & Largest regret & Attained at \\
\midrule
Benchmark & $0$ & $0.061$ & $\tfrac34\varepsilon_{\max}^2=0.098$ & $\varepsilon_0=\varepsilon_{\max}$ \\[2pt]
Agnostic & $0.362$ & $0.242$ & $\tfrac14\varepsilon_{\max}^2=0.033$ & $\varepsilon_0=0$ \\[2pt]
Minimax regret & $0.271$ & $0.197$ & $\tfrac{9}{64}\varepsilon_{\max}^2=0.018$ & $\varepsilon_0=0$ and $\varepsilon_0=\varepsilon_{\max}$ \\
\bottomrule
\end{tabular}
\caption{Three reporting rules for the complier share in the design of \citet{AngristEvans1998},
with $\pi^*=0.061$ and $\varepsilon_{\max}=0.3616$.}\label{tab:illustration}
\end{table}

Table~\ref{tab:illustration} compares the three rules. The benchmark
rule is exposed when monotonicity fails: its regret climbs to $\tfrac34\varepsilon_{\max}^2$ as the
defier share approaches the cap. The agnostic rule is exposed when monotonicity holds: it reports
$0.242$ when the complier share is $0.061$. The minimax-regret rule balances the two failures. Its
largest regret is $44\%$ below that of the agnostic rule and $81\%$ below that of the benchmark rule.

The fraction $\tfrac34$ does not depend on the data. It is the same for every family of sets that
starts from a point-identified benchmark and expands in one direction at a constant rate;
the data enter only through the benchmark value $\pi^*$ and the cap $\varepsilon_{\max}$.
A positive benchmark width generally changes this fraction.

Sampling uncertainty can be incorporated without changing the population rule. If the cap
$\varepsilon_{\max}$ is known, the estimated report is
$\hat m(\varepsilon)=\hat\pi^*+\varepsilon/2$; its variance is constant across tolerances. In practice both the first stage and the
cap are estimated. Since $s_0=0.3616$ is strictly below $1-s_1=0.5774$, the active estimated
cap is $\hat s_0$ with probability approaching one. The plug-in minimax-regret report is therefore
$\hat s_1-\tfrac58\hat s_0$ with probability approaching one. Its first-order sampling
uncertainty comes from the two estimated treatment probabilities; there is no population tie
between the two arguments of the cap in this application. This calculation is distinct from
the clipped-midpoint sampling problem studied in Section~\ref{sec:band_sampling}.

Minimax loss gives a different answer. The largest loss of a tolerance over the states is
$L(\varepsilon;\varepsilon_{\max})=(\varepsilon_{\max}-\varepsilon/2)^2$, which is smallest at
$\varepsilon=\varepsilon_{\max}$: as Section~\ref{sec:mmr} shows in general, it selects the agnostic
rule, here the report $0.242$, whatever the first stage.
\section{A Linear Illustration with Shape Restrictions}\label{sec:linear}

The simple illustration in Section~\ref{sec:illustration} has a one-sided identified set: as the benchmark assumption is relaxed, the upper endpoint moves while the lower endpoint stays fixed. A different configuration arises when the benchmark estimate lies between the worst-case lower and upper bounds. A relaxation can then move both endpoints, and the resulting midpoint need not be monotone over the whole sensitivity range. Here we study an elementary piecewise-linear family that permits both directions of movement. It isolates how asymmetry of the worst-case bounds affects the choice of tolerance and provides closed-form expressions for the population report and its sampling behavior. Section~\ref{sec:sentencing} illustrates the construction with the sentencing data considered by \citet{ManskiNagin1998}.

\subsection{The population rule}\label{sec:band}

Let $\beta^*$ denote the value of the target under a point-identifying benchmark assumption, and let $[\beta^L,\beta^U]$ be the interval obtained when that assumption is abandoned while the other restrictions are maintained. We suppose that $\beta^L\le\beta^*\le\beta^U$ and $\beta^L<\beta^U$. The two nonnegative slacks
\begin{equation}\label{eq:slacks}
   \kappa^L:=\beta^*-\beta^L,\qquad
   \kappa^U:=\beta^U-\beta^*,\qquad
   \rho:=\frac{\kappa^L}{\kappa^U}\in[0,1]
\end{equation}
measure the distances from $\beta^*$ to the worst-case lower and upper endpoints. Without loss for the subsequent formulas we take $\kappa^L\le\kappa^U$, hence $\kappa^U>0$; the reverse configuration follows by reflecting the target about $\beta^*$. The dimensionless ratio $\rho$ captures the location of the benchmark inside the worst-case interval: $\rho=0$ places it at the lower endpoint, while $\rho=1$ places it exactly at the center.

In this illustration the sensitivity parameter $\varepsilon$ measures the maximal displacement of the target from $\beta^*$ in the units of the target itself. Given a tolerance $\varepsilon$, the symmetric neighborhood $[\beta^*-\varepsilon,\beta^*+\varepsilon]$ is intersected with the worst-case interval. Thus the endpoints are respectively the larger of $\beta^*-\varepsilon$ and $\beta^L$, and the smaller of $\beta^*+\varepsilon$ and $\beta^U$:
\begin{equation}\label{eq:band}
   \mathcal I(\varepsilon)=[\beta^*-\varepsilon,\ \beta^*+\varepsilon]\cap[\beta^L,\beta^U],
   \qquad \varepsilon\in[0,\varepsilon_{\max}],\quad \varepsilon_{\max}=\kappa^U .
\end{equation}
We take $\varepsilon_{\max}=\kappa^U$ because this is the smallest tolerance at which the entire worst-case interval has been reached. This family satisfies Assumption~\ref{ass:family}; the example has $\Delta(0)=0$, but that property is \emph{not} used in the general results of Section~\ref{sec:framework}.

The lower endpoint stops moving when $\varepsilon$ reaches $\kappa^L$, whereas the upper endpoint continues moving until $\varepsilon=\kappa^U$. Accordingly, the midpoint $m(\varepsilon)$ and width $\Delta(\varepsilon)$, as defined in \eqref{eq:midpoint}, are
\begin{equation}\label{eq:band_mid}
   m(\varepsilon)=\beta^*+\tfrac12\,(\varepsilon-\kappa^L)_+,
   \qquad
   \Delta(\varepsilon)=\varepsilon+\min\{\varepsilon,\kappa^L\} .
\end{equation}
For $0\le\varepsilon\le\kappa^L$ the family expands symmetrically, so every tolerance produces the same midpoint $\beta^*$. For $\kappa^L<\varepsilon\le\kappa^U$, the lower endpoint is fixed and the midpoint increases with the tolerance. To compare different designs on a common scale, define $\lambda=\varepsilon/\kappa^U\in[0,1]$; the two phases meet at $\lambda=\rho$. We similarly write $\nu=\varepsilon_0/\kappa^U$ for the state indexing the oracle's sensitivity budget, so the regret function in \eqref{eq:regret} can be expressed entirely in terms of $(\lambda,\nu,\rho)$ after dividing by $(\kappa^U)^2$.

When a tolerance is the first argument, we write $R(\varepsilon;u):=R_P(m(\varepsilon);u)$ for the regret of its midpoint report.

\begin{proposition}[The linear rule]\label{prop:linear}
Let the family be the band \eqref{eq:band} with $\rho\in[0,1)$. The largest population regret is
minimized by the unique tolerance
\begin{equation}\label{eq:lambda_rho}
   \varepsilon^{\MMR}=\lambda^{\MMR}(\rho)\,\kappa^U,
   \qquad
   \lambda^{\MMR}(\rho)=\frac{3\rho^2+2\rho+3}{4(1+\rho)} ,
\end{equation}
which lies in the second phase, $\lambda^{\MMR}(\rho)>\rho$. The report and its largest regret are
\begin{equation}\label{eq:theta_rho}
\begin{gathered}
   \theta^{\MMR}=\beta^*+\frac{\kappa^U}{2}\bigl(\lambda^{\MMR}(\rho)-\rho\bigr)
   =\beta^*+\kappa^U\,\frac{(3+\rho)(1-\rho)}{8(1+\rho)},\\
   \max_{\varepsilon_0}R(\varepsilon^{\MMR};\varepsilon_0)
   =\frac{(\kappa^U)^2}{4}\bigl(\lambda^{\MMR}(\rho)-\rho\bigr)\bigl(\lambda^{\MMR}(\rho)+3\rho\bigr).
\end{gathered}
\end{equation}
If $\rho=1$, every tolerance has zero regret in every state.
\end{proposition}

The proof is in Appendix~\ref{app:linear}. The two binding states in Proposition~\ref{prop:two_state} can also be seen directly from the regret formula. Once the researcher's tolerance exceeds $\kappa^L$, the largest regret among less permissive states occurs at $\varepsilon_0=\kappa^L$: the oracle's midpoint is still $\beta^*$, so an upward adjustment of the report is unnecessary at that state. The largest regret among more permissive states occurs at $\varepsilon_0=\kappa^U$, where the oracle reports the midpoint of the widest set and the researcher's smaller tolerance moves the report too little. In normalized units, these two losses are
\[
 f(\lambda)=\tfrac14(\lambda-\rho)(\lambda+3\rho),\qquad
 g(\lambda)=\tfrac14(1-\lambda)(3-\lambda+2\rho).
\]
The first increases and the second decreases over the second phase. Their equality yields \eqref{eq:lambda_rho}. At $\rho=0$ it reduces to the fraction $3/4$ from Section~\ref{sec:illustration}.

The normalized optimal tolerance in Proposition~\ref{prop:linear} depends on the design only through the asymmetry $\rho$.

When $\rho=1$, the worst-case bounds are symmetric about $\beta^*$, and
$m(\varepsilon)=\beta^*$ at every budget. Every tolerance is then optimal,
but all yield the same unique scalar report, $\beta^*$. This is the
common-center case of Proposition~\ref{prop:general_loss}.

For asymmetric bands, the optimal tolerance changes little with $\rho$.
Indeed, $\lambda^{\MMR}(\rho)$ is
$\tfrac34$ at $\rho=0$, reaches its minimum $\sqrt3-1$ at
$\rho=(2\sqrt3-3)/3$, returns to $\tfrac34$ at $\rho=\tfrac13$,
and approaches one as $\rho\uparrow1$. Thus the MMR tolerance is always
at least $\sqrt3-1$ of the distance to the worst-case bounds when
$\rho<1$. The main effect of asymmetry is on the location of the report,
not on the fraction of the tolerance range selected.

\subsection{The rule with estimated bounds}\label{sec:band_sampling}

The population expressions above depend on the three primitives $(\beta^*,\beta^L,\beta^U)$. In an application, each is estimated from the same sample. Write their estimates as $(\hat\beta^*,\hat\beta^L,\hat\beta^U)$. Their sampling errors may be correlated because the same observations enter the benchmark estimate and both bound estimates. We use the following Gaussian approximation to describe this joint uncertainty, holding the population tolerance range fixed.

\begin{assumption}[Gaussian estimates]\label{ass:gauss3}
The estimates satisfy
\[
   \sqrt n\,\bigl(\hat\beta^*-\beta^*,\ \hat\beta^L-\beta^L,\ \hat\beta^U-\beta^U\bigr)\sim N(0,\Sigma),
   \qquad
   \Sigma=\begin{pmatrix}\Sigma_{**}&\Sigma_{*L}&\Sigma_{*U}\\ \Sigma_{*L}&\Sigma_{LL}&\Sigma_{LU}\\ \Sigma_{*U}&\Sigma_{LU}&\Sigma_{UU}\end{pmatrix}.
\]
\end{assumption}

The $3\times3$ matrix $\Sigma$ is the covariance matrix of the \emph{root-$n$ errors} of these primitives; for example, $\Sigma_{*L}=\Cov(\sqrt n(\hat\beta^*-\beta^*),\sqrt n(\hat\beta^L-\beta^L))$. It describes joint root-$n$ uncertainty for this particular estimated family; no functional Gaussian-process approximation is required. The upper-left entry $\Sigma_{**}$ describes benchmark-estimation noise, while the remaining entries describe the bound variances and cross-covariances. In the exact Gaussian approximation, the covariance matrix of the estimates themselves is $\Sigma/n$.

\paragraph{The midpoint near the switch points.} At a \emph{fixed} candidate tolerance $\varepsilon$, the lower and upper estimated endpoints are obtained by the same maximum and minimum as in \eqref{eq:band}, with the three estimated primitives substituted. Their arithmetic midpoint is
\begin{equation}\label{eq:band_mhat}
   \hat m(\varepsilon)=\tfrac12\Bigl(\max\{\hat\beta^*-\varepsilon,\hat\beta^L\}+\min\{\hat\beta^*+\varepsilon,\hat\beta^U\}\Bigr).
\end{equation}
Away from the switch point $\kappa^L$ and the terminal tolerance $\kappa^U$, the same arguments determine the extrema with probability approaching one. In the first phase the midpoint is asymptotically $\hat\beta^*$, whereas in the second it is asymptotically $\tfrac12(\hat\beta^L+\hat\beta^*+\varepsilon)$. Thus their variances have the forms $\sigma_0^2/n$ and $\sigma_1^2/n$, where
\begin{equation}\label{eq:band_var}
   \sigma_0^2:=\Sigma_{**},\qquad
   \sigma_1^2:=\tfrac14\bigl(\Sigma_{**}+2\Sigma_{*L}+\Sigma_{LL}\bigr).
\end{equation}
At the two switch points, $\varepsilon=\kappa^L$ and $\varepsilon=\kappa^U$, the two arguments have
the same population value. The estimated midpoint then contains the maximum or the minimum of two
normal variables with equal means. Such a midpoint generally has a bias of order $n^{-1/2}$,
including for states within order $n^{-1/2}$ of a switch point. The first-order bias can vanish,
however, when the errors in the tied arguments coincide. A reference experiment in which every estimated midpoint is unbiased therefore does not describe this
clipped-midpoint construction. In the nondegenerate case, sampling can change the regret of a
state near a switch point at order $n^{-1/2}$, rather than only through the order-$1/n$
variance term of an unbiased midpoint. The uniform rate bound below does not require
this first-order correction to be nonzero.

\paragraph{The feasible report.} The population solution uses $\kappa^L$, $\kappa^U$, and their ratio $\rho$, none of which is observed directly. Their sample analogues are $\hat\kappa^L=\hat\beta^*-\hat\beta^L$, $\hat\kappa^U=\hat\beta^U-\hat\beta^*$, and $\hat\rho=\hat\kappa^L/\hat\kappa^U$. Substituting these into the population report \eqref{eq:theta_rho} gives
\begin{equation}\label{eq:theta_hat}
   \hat\theta_{\mathrm{alg}}^{\MMR}:=\hat\beta^*+\hat\kappa^U\,\frac{(3+\hat\rho)(1-\hat\rho)}{8(1+\hat\rho)} ,
\end{equation}
so the tolerance $\lambda^{\MMR}(\hat\rho)\hat\kappa^U$ is itself estimated.
For a feasible implementation, order the estimated terminal endpoints, project
$\hat\beta^*$ onto their interval, and apply the population rule to the resulting
nonempty nested bands, reflecting the formula if the lower slack is larger.
Denote this report by $\hat\theta^{\MMR}$; if the terminal interval collapses,
use its common endpoint. At $0<\rho<1$, it equals
\eqref{eq:theta_hat} with probability approaching one. At $\rho=0$,
the difference is $O_P(n^{-1})$, so the same first-order distribution applies.
The fixed-tolerance reference calculation in \eqref{eq:band_mhat} continues
to use the unprojected Gaussian estimates.

\begin{proposition}[The linear rule with estimated bounds]\label{prop:linear_n}
Let the family be the band \eqref{eq:band} with $\rho\in[0,1)$, and let
Assumption~\ref{ass:gauss3} hold. Let $R_n:=L_n-L_n^*$ be the regret of the estimated
midpoints \eqref{eq:band_mhat}, where $L_n(\varepsilon;u):=\max_{\beta\in\mathcal I(u)}\E[(\hat m(\varepsilon)-\beta)^2]$ and $L_n^*(u):=\inf_{t\in[0,\kappa^U]}L_n(t;u)$, and let
$c_n:=2(\beta^U-\beta^L)\sqrt{\operatorname{tr}\Sigma/n}+\operatorname{tr}\Sigma/n$.
The infimum defining the oracle is taken separately in each state, so $R_n\geq0$.
\begin{enumerate}
\item[\textup{(a)}] \textup{(Tolerance)} For all tolerances and states,
$|R_n(\varepsilon;\varepsilon_0)-R(\varepsilon;\varepsilon_0)|\le2c_n$. Hence the population tolerance
of Proposition~\ref{prop:linear} satisfies
\begin{equation}\label{eq:lambda_n}
   \sup_{\varepsilon_0}R_n(\varepsilon^{\MMR};\varepsilon_0)
   \le\inf_{\varepsilon}\sup_{\varepsilon_0}R_n(\varepsilon;\varepsilon_0)+4c_n,
\end{equation}
and every sequence of tolerances $\lambda_n\kappa^U$ that minimizes $\sup_{\varepsilon_0}R_n$ up to
$o(n^{-1/2})$ has $\lambda_n-\lambda^{\MMR}(\rho)=O(n^{-1/2})$.
\item[\textup{(b)}] \textup{(Report)} The feasible version of \eqref{eq:theta_hat} satisfies
\begin{equation}\label{eq:theta_clt}
   \sqrt n\,\bigl(\hat\theta^{\MMR}-\theta^{\MMR}\bigr)\ \xrightarrow{d}\ N\bigl(0,\ w(\rho)'\,\Sigma\,w(\rho)\bigr),
\end{equation}
where the weights on $(\hat\beta^*,\hat\beta^L,\hat\beta^U)$ are
\begin{equation}\label{eq:weights_rho}
   w(\rho)=\Bigl(\frac{\rho}{1+\rho},\ \ \frac{5+2\rho+\rho^2}{8(1+\rho)^2},\ \ \frac{3+6\rho-\rho^2}{8(1+\rho)^2}\Bigr),
\end{equation}
which are nonnegative and sum to one.
\end{enumerate}
\end{proposition}

The proof is in Appendix~\ref{app:linear}. Part~\textup{(a)} shows that the
population tolerance remains nearly optimal when the bounds are estimated.
Its uniform error bound is $O(n^{-1/2})$, which reflects the possible first-order
effect of clipping at the switch points. These are upper bounds: covariance restrictions may eliminate
the first-order kink effect, so the $n^{-1/2}$ rate need not be attained.

Part~\textup{(b)} concerns the feasible report. It remains valid when the exact Gaussian law in Assumption~\ref{ass:gauss3} is replaced by joint convergence of the root-$n$ estimation errors to $N(0,\Sigma)$, because its proof uses only the delta method and the feasible projection argument.
The weights $w(\rho)$ are the derivatives of the population report with
respect to $(\beta^*,\beta^L,\beta^U)$. They transmit the joint
root-$n$ estimation error of these three quantities to the report.
At $\rho=0$, the bound estimates receive weights $\tfrac58$ and
$\tfrac38$; as $\rho\uparrow1$, the benchmark's weight increases to
$\tfrac12$. The report's asymptotic variance is therefore determined by
the full covariance matrix $\Sigma$, including its off-diagonal entries.
Because $\hat\rho$ enters the plug-in formula, this variance already
accounts for estimating the reporting tolerance.

The two conclusions address distinct sources of sampling uncertainty:
clipping can affect the choice of tolerance, while estimation of the
three primitives affects the reported value. The fixed-$P$ asymptotic
target remains $\theta^{\MMR}$. In practice one uses
the feasible tolerance determined by the above convention and reports
$\hat\theta^{\MMR}$ with standard error
$\bigl(w(\hat\rho)'\hat\Sigma\,w(\hat\rho)/n\bigr)^{1/2}$.
\section{Empirical Illustrations}\label{sec:empirical}

The two applications compute the minimax-regret report from estimated sensitivity families. The juvenile-sentencing example uses the
linear family of Section~\ref{sec:linear}; the fertility example uses the potential-outcomes model of
Appendix~\ref{sec:duality} and the trimming result in Appendix~\ref{app:empirical_trimming}. In each
case we evaluate the population criterion at empirical moments and suppress $P$ in the notation.
Appendix~\ref{sec:duality} also derives an exact sensitivity family for a sample-selection design, in
which the benchmark is partially identified and the midpoint moves with the budget.

\subsection{Juvenile sentencing and recidivism}\label{sec:sentencing}

This subsection applies Section~\ref{sec:linear} to the data of \citet{ManskiNagin1998}.

\citet{ManskiNagin1998} ask whether confinement in a residential facility reduces recidivism relative
to a non-residential program. Their data cover male offenders who entered Utah's juvenile-justice
system before age~16. Let $D=1$ denote confinement and let $Y=1$ record the absence of a new referral
within 24 months following treatment, the outcome definition of
\citet{Stoye2009Offenders}. The target is the average effect of confinement,
$\beta=\E[Y(1)-Y(0)]$. With $p:=\Pr(D=1)$ and $\mu_d:=\E[Y\mid D=d]$, the published rounded
proportions are
\begin{equation}\label{eq:mn_cal}
   p=0.11,\qquad \mu_1=0.23,\qquad \mu_0=0.41 .
\end{equation}
We retain these rounded inputs throughout the calculation; the underlying sample contains
$13{,}197$ offenders \citep{Stoye2009Offenders}.

The benchmark is missing at random: the offenders whom the courts confine are comparable to those
whom they do not. Under it $\beta=\beta^*:=\mu_1-\mu_0=-0.18$, so confinement appears to lower the
probability of avoiding a new referral by eighteen percentage points. Unlike monotonicity, this assumption can fail in either
direction: courts may confine the offenders whose risk of recidivism is highest, or lowest.

Without the benchmark, the data say nothing about the outcome an offender would have had under the
sentence he did not receive. Because $Y$ is binary, the mean of that outcome in each arm lies in
$[0,1]$, and placing it at $0$ or $1$ gives the worst-case bounds of \citet{manski1990},
\begin{align*}
   \beta^U&=\bigl[p\mu_1+(1-p)\bigr]-(1-p)\mu_0=0.5504,\\
   \beta^L&=p\mu_1-\bigl[(1-p)\mu_0+p\bigr]=-0.4496 .
\end{align*}
In the notation of \eqref{eq:slacks},
\begin{equation}\label{eq:mn_slacks}
   \kappa^L=0.2696,\qquad \kappa^U=0.7304,\qquad \rho\simeq0.369 .
\end{equation}
The benchmark value is well inside the bounds and far from their center.

By Proposition~\ref{prop:linear}, $\lambda^{\MMR}(0.369)=0.757$, so
\begin{equation}\label{eq:mn_report}
   \varepsilon^{\MMR}=0.553,\qquad \theta^{\MMR}=-0.038 .
\end{equation}
Table~\ref{tab:sentencing} compares the three rules. The benchmark report says that confinement lowers
the probability of avoiding a new referral by eighteen points, and the agnostic report says that it raises this probability
by five. The minimax-regret report keeps the sign of the benchmark report at about a fifth of its
size. Its largest regret is $66\%$ below that of the benchmark rule and $46\%$ below that of the
agnostic rule.

\begin{table}[t]
\centering
\begin{tabular}{lcccc}
\toprule
Rule & Tolerance $\lambda$ & Report & Largest regret & Attained at \\
\midrule
Benchmark & $0$ & $-0.180$ & $0.283$ & $\varepsilon_0=\varepsilon_{\max}$ \\
Agnostic & $1$ & $\phantom{-}0.050$ & $0.177$ & $\varepsilon_0=\kappa^L$ \\
Minimax regret & $0.757$ & $-0.038$ & $0.097$ & $\varepsilon_0=\kappa^L$ and $\varepsilon_0=\varepsilon_{\max}$ \\
\bottomrule
\end{tabular}
\caption{Three reporting rules for the effect of confinement in the data of
\citet{ManskiNagin1998}, with the band family \eqref{eq:band} and $\rho=0.369$.}\label{tab:sentencing}
\end{table}

The budget $\varepsilon^{\MMR}\simeq0.5531$ makes the midpoint of the sensitivity interval equal to
the point report.

In Table~\ref{tab:sentencing} the only shape restriction is the support of the outcome. It places the
benchmark value closer to the lower bound, so the report moves up, from $-0.180$ to $-0.038$.

Suppose instead that the researcher is willing to sign the selection. Courts may confine the
offenders they consider at higher risk, so that the confined would do no better than the others under
either sentence,
\begin{equation}\label{eq:mts}
   \E[Y(d)\mid D=1]\le\E[Y(d)\mid D=0],\qquad d\in\{0,1\},
\end{equation}
a restriction of the kind that \citet{ManskiPepper2000} call monotone treatment selection.\footnote{The
skimming model of \citet{ManskiNagin1998}, in which judges sort offenders by risk, is a model of this
kind.} Under \eqref{eq:mts}, $\E[Y(1)]\ge\mu_1$ and $\E[Y(0)]\le\mu_0$, so the effect of confinement is
at least its benchmark value and the family is
\[
   \mathcal I(\varepsilon)=[\beta^*,\ \beta^*+\varepsilon],\qquad \varepsilon_{\max}=\kappa^U .
\]
This is the one-sided family of Section~\ref{sec:illustration}, with $\rho=0$. The rule adopts
$\tfrac34\kappa^U$ and reports $\beta^*+\tfrac38\kappa^U\simeq0.094$: confinement raises the probability
of avoiding a new referral. If the inequality in \eqref{eq:mts} is reversed, so that courts confine the better
risks, the family is $[\beta^*-\varepsilon,\beta^*]$ with $\varepsilon_{\max}=\kappa^L$, and the
report is $\beta^*-\tfrac38\kappa^L\simeq-0.281$. Table~\ref{tab:shape} collects the three cases. They use
the same data, the same benchmark and the same criterion, and they report effects of different sign.

\begin{table}[t]
\centering
\begin{tabular}{lccc}
\toprule
Shape restriction & Worst-case bounds & $\rho$ & Report $\theta^{\MMR}$ \\
\midrule
Binary outcome only & $[-0.450,\,0.550]$ & $0.369$ & $-0.038$ \\
and the confined are worse risks & $[-0.180,\,0.550]$ & $0$ & $\phantom{-}0.094$ \\
and the confined are better risks & $[-0.450,\,{-0.180}]$ & $0$ & $-0.281$ \\
\bottomrule
\end{tabular}
\caption{The minimax-regret report for the effect of confinement under three shape restrictions. The
data and the benchmark value, $\beta^*=-0.180$, are the same in the three rows.}\label{tab:shape}
\end{table}

Under an i.i.d. binary-cell sampling model with $n=13{,}197$, the estimates
$(\hat p,\hat\mu_1,\hat\mu_0)$ are asymptotically independent with asymptotic variances $p(1-p)/n$,
$\mu_1(1-\mu_1)/(pn)$ and $\mu_0(1-\mu_0)/((1-p)n)$, and the benchmark value and the bounds are smooth
functions of them. The delta method gives the limiting covariance matrix of their joint root-$n$ Gaussian limit, in the order
$(\hat\beta^*,\hat\beta^L,\hat\beta^U)$,
\begin{equation}\label{eq:mn_sigma}
   \Sigma=\begin{pmatrix}1.882&0.419&0.419\\0.419&0.247&0.247\\0.419&0.247&0.247\end{pmatrix}.
\end{equation}
The two bounds have the same sampling error, because $\beta^U-\beta^L=1$ whatever the data. The
benchmark value is far noisier than the bounds: it is a difference of two arm means, and the confined
arm holds only $11\%$ of the sample, while the bounds replace the missing outcomes by known constants.
The variances \eqref{eq:band_var} of the midpoint are $\sigma_0^2=1.88$ in the first phase and
$\sigma_1^2=0.74$ in the second.

At $\rho=0.369$, \eqref{eq:weights_rho} gives the derivative vector
$w=(0.270,\ 0.392,\ 0.339)$. Proposition~\ref{prop:linear_n}\textup{(b)} gives
\begin{equation}\label{eq:mn_se}
   \hat\theta^{\MMR}=-0.038\quad(0.006),
   \qquad
   \hat\beta^*=-0.180\quad(0.012),
\end{equation}
with asymptotic delta-method standard errors in parentheses under the stated sampling model.
The standard error of the minimax-regret report is about half that of the benchmark report. Its
sampling error combines the errors in the benchmark and the bounds, with approximately $73\%$ of
the derivative weight on the bounds. These standard errors describe estimation of the reporting
functional.

\subsection{Angrist--Evans: fertility and maternal labor supply}\label{sec:ae_empirical}

\citet{AngristEvans1998} instrument a third birth with the sex composition of a mother's first two children. We use their 1980 Census extract and keep women aged 21--35 who are married with spouse present and have at least two children, the second at least one year old. This leaves $n=364{,}299$ mothers. The sample is defined by these restrictions alone and need not coincide with the samples in their tables. Let $Z=1$ indicate that the first two children have the same sex, $D=1$ that the mother has at least three children, and $Y=1$ that she worked for pay. The treatment effect of interest is the effect of having a third child on labor supply among compliers, the mothers with $D(1)>D(0)$.

The same-sex instrument changes the probability of another birth, but monotonicity is not automatic. Parents seeking a mixture of boys and girls may be encouraged by having two children of the same sex, while other parents with sex-specific preferences may respond in the opposite direction. In the response-type terminology of compliers and defiers, the first group can include compliers, whereas the latter can include defiers. We maintain instrument exogeneity and the exclusion restriction for this exercise, while allowing a budget on the share of defiers. Direct effects of sibling sex composition on maternal labor supply would be a separate violation of exclusion and are not covered by this budget \citep{rosenzweig2000natural}.

The first stage is positive and the Wald estimate is negative,
\begin{equation}\label{eq:ae_full_inputs}
\begin{gathered}
 s_0=0.3616,\qquad s_1=0.4225,\qquad \delta_D=s_1-s_0=0.0610,\\
 \delta_Y=-0.00866,\qquad \beta^*=\frac{\delta_Y}{\delta_D}=-0.1421,
\end{gathered}
\end{equation}
where $\delta_Y$ is the difference of mean outcomes between the instrument arms and all ratios use unrounded moments. Thus the benchmark monotone model attributes a $14.2$-percentage-point reduction in paid work to having a third child among compliers. From treatment shares alone, the maximal possible defier share is $e_{\max}=\min\{s_0,1-s_1\}=0.3616$. The observed first stage also implies that any law with exact defier share $e$ has complier share $\delta_D+e$. This last identity is the basis of the simple point-reporting illustration in Section~\ref{sec:illustration}.

The labor-supply LATE requires more information than the first stage. Write $n_{zd}=P(Y=1,D=d\mid Z=z)$ and $z_{zd}=P(Y=0,D=d\mid Z=z)$ for the eight observed cell masses. In the sample,
\begin{equation}\label{eq:ae_cells}
\begin{aligned}
 n_{00}&=0.3754, & z_{00}&=0.2630, & n_{01}&=0.1750, & z_{01}&=0.1866,\\
 n_{10}&=0.3388, & z_{10}&=0.2386, & n_{11}&=0.2029, & z_{11}&=0.2197 .
\end{aligned}
\end{equation}
Defiers can appear only in the cells $(z,d)=(0,1)$ and $(1,0)$, so $n_{01}$, $z_{01}$, $n_{10}$ and $z_{10}$, together with $\delta_Y$ and $\delta_D$, are the inputs to the two-cell trimming formulas of Proposition~\ref{prop:late_trim}.

Sharpness of those formulas requires the observable measure inequalities in
\eqref{eq:late_measure_dominance}. For a binary outcome they are four inequalities between cell
masses, and all four hold in the sample:
\begin{gather*}
 n_{11}-n_{01}=0.0279,\qquad z_{11}-z_{01}=0.0331,\\
 n_{00}-n_{10}=0.0365,\qquad z_{00}-z_{10}=0.0244 .
\end{gather*}
By Proposition~\ref{prop:late_trim}, the bounds below are therefore sharp for the observed joint
distribution.

For the binary outcome, the upper and lower sums of a mass $e$ in observed cell $(z,d)$ are $G_{zd}^+(e)=\min\{e,n_{zd}\}$ and $G_{zd}^-(e)=\max\{0,e-z_{zd}\}$. At an \emph{exact} defier share $e$, the upper and lower effects are therefore
\begin{equation}\label{eq:ae_binary_formula}
\begin{split}
 U(e)&=\frac{\delta_Y+\min\{e,n_{01}\}-\max\{0,e-z_{10}\}}{\delta_D+e},\\
 L(e)&=\frac{\delta_Y+\max\{0,e-z_{01}\}-\min\{e,n_{10}\}}{\delta_D+e}.
\end{split}
\end{equation}
The sensitivity parameter is an \emph{upper budget}: the associated bounds are $\tau_U(\varepsilon)=\max_{0\le e\le\varepsilon}U(e)$ and $\tau_L(\varepsilon)=\min_{0\le e\le\varepsilon}L(e)$, for $\varepsilon\le e_{\max}$. Because the outcome is binary, the programs can be evaluated by checking the endpoints and finitely many changes of formula in these piecewise-rational functions. This calculation avoids enumerating the joint potential-outcome distribution, while preserving its sharpness under the conditions stated above.

Table~\ref{tab:ae_curve} evaluates the sensitivity curve at the benchmark, the two binding budgets,
the budget whose midpoint equals the report, and the maximal budget. These are upper bounds on the
share of defiers that may be present; none estimates their actual share.

\begin{table}[t]
\centering
\caption{Sensitivity curve for the complier effect of a third child on paid work, 1980 Census
extract. Budgets and endpoints are rounded after calculation.}
\label{tab:ae_curve}
\begin{tabular}{rrrrr}
\toprule
Budget $\varepsilon$ & Lower & Upper & Midpoint & Width \\
\midrule
0.0000 & $-0.1421$ & $-0.1421$ & $-0.1421$ & 0.0000 \\
0.0238 & $-0.3833$ & $\phantom{-}0.1790$ & $-0.1021$ & 0.5623 \\
0.0949 & $-0.6644$ & $\phantom{-}0.5533$ & $-0.0556$ & 1.2177 \\
0.1750 & $-0.7784$ & $\phantom{-}0.7050$ & $-0.0367$ & 1.4833 \\
0.3616 & $-0.7887$ & $\phantom{-}0.7050$ & $-0.0419$ & 1.4937 \\
\bottomrule
\end{tabular}
\end{table}

The minimax-regret criterion of Section~\ref{sec:framework} compares a common point report with a midpoint oracle that knows the permitted sensitivity budget. When applied to the LATE family in Table~\ref{tab:ae_curve}, the population criterion selects $\theta^{\MMR}\approx-0.0556$. The two binding states are $\varepsilon^-\approx0.0238$ and $\varepsilon^+\approx0.1750$, with midpoints approximately $-0.1021$ and $-0.0367$ and widths $0.5623$ and $1.4833$. Proposition~\ref{prop:two_state} represents the optimal point report as a weighted average of those midpoints. Equation~\eqref{eq:two_state_alpha} gives approximately $71\%$ weight on the second, wider state.

\begin{table}[t]
\centering
\caption{Three population point reports for the Angrist--Evans complier labor-supply effect. The last column is the proportional reduction in maximal regret achieved by the minimax-regret report relative to the rule in that row.}
\label{tab:ae_reports}
\begin{tabular}{lrr}
\toprule
Reporting rule & Point report & MMR improvement \\
\midrule
Benchmark (monotone Wald) & $-0.1421$ & $83\%$ \\
Agnostic (full-budget midpoint) & $-0.0419$ & $25\%$ \\
Minimax regret & $-0.0556$ & reference \\
\bottomrule
\end{tabular}
\end{table}

Table~\ref{tab:ae_reports} compares the three numerical reports. The minimax-regret report retains the negative sign of the monotone LATE but reduces its magnitude to about $5.6$ percentage points. It decreases maximal regret by approximately $83\%$ relative to reporting the benchmark estimate and by $25\%$ relative to reporting the fully agnostic midpoint. These percentages measure the loss relative to a budget-specific midpoint oracle; they are not confidence levels or reductions in estimation variance.

For $0\le\varepsilon\le n_{01}$, the midpoint of the upper-budget curve is
$m(\varepsilon)=\delta_Y/(\delta_D+\varepsilon)$, so the report is the midpoint at the budget
\begin{equation}\label{eq:ae_report_budgets}
   \varepsilon^{\MMR}
      =\frac{\delta_Y}{\theta^{\MMR}}-\delta_D\simeq0.0949 .
\end{equation}
This budget expresses the report as the midpoint of a set in the family; it is not an estimate of the
share of defiers.

The numbers above are sample analogues. A nonparametric bootstrap with $1{,}000$ resamples of the
$364{,}299$ mothers recomputes the eight cells, the sensitivity curve, the binding budgets and the
report in every draw. It gives standard errors of $0.027$ for the Wald estimate and $0.011$ for the
minimax-regret report, and a percentile interval of $[-0.076,-0.035]$ for the latter. The report
is therefore estimated more than twice as precisely as the benchmark estimate, and it is negative
beyond sampling error. The binding budgets are stable across draws, with bootstrap standard
deviations below $0.001$.

Two qualifications apply. The upper binding budget sits at a kink of the sensitivity curve,
$\varepsilon^+=n_{01}$, where a smooth plug-in argument does not apply, and we do not prove validity
of the bootstrap there. The interval above concerns the reporting functional $\theta^{\MMR}(P)$; it
is not a confidence interval for the complier effect, which the sensitivity interval
$\mathcal I(\varepsilon)$ bounds only for a given budget.

\appendix
\section{Proofs for Section~\ref{sec:framework}}\label{app:general_loss}

\subsection*{Proof of Proposition~\ref{prop:general_loss}}

\begin{proof}
For each budget, write $m=m(P,\varepsilon)$ and
$\Delta=\Delta(P,\varepsilon)\geq0$. The regret is
\[
 R_P(\theta;\varepsilon)
 =\theta^2-2m\theta+m^2+\Delta|\theta-m|.
\]
Therefore
\[
 F_P(\theta)=\theta^2+
 \max_{\varepsilon\in[0,\varepsilon_{\max}]}
 \{-2m(P,\varepsilon)\theta+m(P,\varepsilon)^2
                       +\Delta(P,\varepsilon)|\theta-m(P,\varepsilon)|\}
\]
is strongly convex: the expression after $\theta^2$ is a supremum of convex
functions of $\theta$. It is continuous, and $\Theta_P$ is compact.
Consequently it has a unique minimizer.

Let $a=\min_\varepsilon m(P,\varepsilon)$ and
$b=\max_\varepsilon m(P,\varepsilon)$. Projecting a report outside $[a,b]$
onto that interval strictly reduces its distance from every midpoint.
Since $d^2+\Delta d$ is strictly increasing in $d\geq0$, this projection
reduces maximum regret. Hence the minimizer belongs to $[a,b]$.
Continuity of $m(P,\cdot)$ on the connected budget interval implies that
every value in $[a,b]$ is attained. This proves part (i).

If all intervals are centered at $c(P)$, their midpoints equal $c(P)$.
The regret formula gives zero regret there and strictly positive regret
at every other report in every state. Integrating against any prior or
posterior gives the same unique optimizer and value zero. The value of
learning the budget is zero for every prior, so every prior is least
favorable. This proves part (ii).

Finally, $V^{\MMR}(P)=0$ would require the minimizing report to have zero
regret at every budget, and hence to equal every midpoint. Nonconstant
midpoints exclude this possibility. Existence of the minimizer and
nonnegativity of regret then give $V^{\MMR}(P)>0$, proving part (iii).
\end{proof}

\subsection{Other symmetric losses}\label{app:general_loss_extension}

The common-center conclusion does not depend on the quadratic form.
Let $\phi:\R\to\R$ be even and strictly convex, and define
\[
 L_{\phi,P}(\theta;\varepsilon)
 =\max_{\beta\in\I(P,\varepsilon)}\phi(\theta-\beta),\qquad
 L_{\phi,P}^*(\varepsilon)=\min_{\theta\in\Theta_P}
                         L_{\phi,P}(\theta;\varepsilon),\qquad
 R_{\phi,P}=L_{\phi,P}-L_{\phi,P}^*.
\]
For this paragraph,
$\operatorname{EVPI}_P(\pi)=
\min_{\theta\in\Theta_P}\int R_{\phi,P}(\theta;\varepsilon)\pi(d\varepsilon)$.
If the intervals are symmetric about $c(P)$, the unique report is $c(P)$
under minimax regret and under expected regret for every prior or posterior.
Their values are zero. The following three steps establish the claim.

\begin{proof}[Argument]
Fix a budget $\varepsilon_0$, abbreviate
$m=m(\varepsilon_0)$ and $r=\Delta(\varepsilon_0)/2\ge0$.
The sharp identified interval is $[m-r,m+r]$.

\emph{Step 1: even strictly convex loss increases with absolute error.}
Symmetry means $\phi(t)=\phi(-t)$. If $0\le s<t$, write
$s=\alpha t+(1-\alpha)(-t)$ with
$\alpha=(1+s/t)/2\in(0,1)$. Strict convexity implies
\[
 \phi(s)<\alpha\phi(t)+(1-\alpha)\phi(-t)=\phi(t).
\]
Thus $\phi$ is strictly increasing on $[0,\infty)$ and,
by evenness, the loss is strictly increasing in the absolute
reporting error. For any $\beta\in[m-r,m+r]$, the triangle inequality
gives
\[
 |\theta-\beta|=|(\theta-m)-(\beta-m)|
 \le|\theta-m|+|\beta-m|\le|\theta-m|+r.
\]
The upper bound is attained by $\beta=m-r$ if $\theta\ge m$,
and by $\beta=m+r$ if $\theta<m$; if $\theta=m$, either
endpoint attains it. Hence
\[
 \max_{\beta\in[m-r,m+r]}\phi(\theta-\beta)
 =\phi(r+|\theta-m|).
\]
This proves the expression for statewise worst-case loss used below.

\emph{Step 2: minimize the worst-case loss for the oracle.}
For any report $\theta$, $r+|\theta-m|\ge r$;
strict monotonicity yields
\[
 \phi(r+|\theta-m|)\ge\phi(r),
\]
with equality if and only if $\theta=m$. Because $m$ belongs
to $[\beta_L(P),\beta_U(P)]$, this report is admissible for the statewise oracle optimization. The oracle therefore
uniquely reports $m$ and achieves loss $\phi(r)$, proving the oracle claim.
The argument allows $r>0$, including at $\varepsilon_0=0$.

\emph{Step 3: subtract oracle risk and consider priors.}
Subtracting $\phi(r)$ from the worst-case loss yields
\[
 R_{\phi,P}(\theta;\varepsilon_0)
 =\phi\bigl(r+|\theta-m(\varepsilon_0)|\bigr)-\phi(r).
\]
If $m(\varepsilon_0)=c$ for every budget, the right-hand side
is zero at $\theta=c$ and strictly positive at every $\theta\ne c$
in every state. Thus $c$ uniquely minimizes maximum regret and
has value zero. Integrating the same pointwise strict inequality
against any probability distribution $\pi$ over budgets establishes
that $c$ uniquely minimizes $\int R_{\phi,P}(\theta;\varepsilon_0)
\,\pi(d\varepsilon_0)$, with value zero. This argument is
unchanged after conditioning on any signal $S$ and replacing
$\pi$ by its posterior $\pi(\cdot\mid S)$.

To be precise, by the definition of $\operatorname{EVPI}_P(\pi)$ the prior-specific value of
perfectly learning the budget is \(\min_{\theta\in[\beta_L(P),\beta_U(P)]}
\int R_{\phi,P}(\theta;\varepsilon_0)\,\pi(d\varepsilon_0)\).
It is zero for every prior under the common-center condition,
so all priors maximize it and are least favorable. Finally, if
$m(\varepsilon)$ is nonconstant, choose two budgets with different
midpoints. No single report attains zero regret at both budgets.
For a prior assigning positive mass to each of them, compactness
of the report set and continuity of regret imply strictly positive
minimum expected regret. Likewise compactness and continuity
show positive minimax regret. This extends the nondegeneracy conclusion to the stated class of losses.
\end{proof}

\subsection{Proof of Proposition~\ref{prop:two_state}}\label{app:two_state}

\begin{proof}
Fix $P$ and suppress it in this proof. Let
\[
 f_\varepsilon(\theta)
 =(\theta-m(\varepsilon))^2
    +\Delta(\varepsilon)|\theta-m(\varepsilon)|,
 \qquad F(\theta)=\max_\varepsilon f_\varepsilon(\theta).
\]
By Proposition~\ref{prop:general_loss}, the minimizer is unique and its value is positive when the midpoint path is nonconstant. Put
$a=\min_\varepsilon m(\varepsilon)$ and $b=\max_\varepsilon m(\varepsilon)$, so $a<b$. Projection onto $[a,b]$ reduces every regret outside this interval. It remains to show that the optimizer lies strictly inside it.

At $\theta=a$, $F(a)>0$, so every active budget has $m(\varepsilon)>a$ and derivative
\[
 f'_\varepsilon(a)=2\{a-m(\varepsilon)\}-\Delta(\varepsilon)<0.
\]
The active set is compact, and the largest of these derivatives is strictly negative. The directional-derivative formula for the maximum of a continuous compact family of convex functions therefore gives $F'_+(a)<0$. At $b$, every active derivative is strictly positive, so moving left reduces $F$. Hence
\[
 a<\theta^{\MMR}<b.
\]
Because $[a,b]\subseteq\Theta_P$, this is also an interior optimum in the report space.

Let
\[
 A^*=\{\varepsilon:f_\varepsilon(\theta^{\MMR})=F(\theta^{\MMR})\}
\]
be the nonempty compact set of binding budgets. Its members have midpoints different from $\theta^{\MMR}$, because a coincident midpoint would have zero regret whereas $F(\theta^{\MMR})>0$. The active regret functions are therefore differentiable at the optimizer. Their derivatives form a compact set excluding zero. The subgradient rule for a pointwise maximum gives
\[
 0\in\operatorname{co}
    \{f'_\varepsilon(\theta^{\MMR}):\varepsilon\in A^*\},
\]
where $\operatorname{co}$ denotes the convex hull. It follows that two active derivatives have opposite signs. Choose the corresponding budgets so that
$m^-<\theta^{\MMR}<m^+$. No ordering of the numerical budgets is required.

Write $A=\theta^{\MMR}-m^->0$ and $B=m^+-\theta^{\MMR}>0$. Since both budgets are binding,
\[
 A(A+\Delta^-)=B(B+\Delta^+),\qquad A+B=d.
\]
Substituting $B=d-A$ and cancelling $A^2$ gives
\[
 A(2d+\Delta^-+\Delta^+)=d(d+\Delta^+).
\]
Thus $A=\alpha d$ with $\alpha$ as in \eqref{eq:two_state_alpha}, establishing \eqref{eq:two_state_weights}. Its numerator is positive and its denominator exceeds that numerator by $d+\Delta^->0$, so $0<\alpha<1$.

The derivatives of the two active regrets at the report are $2A+\Delta^-$ and $-(2B+\Delta^+)$. The probabilities in \eqref{eq:lf_weights} can be written
\[
 \omega_-=
   \frac{2B+\Delta^+}{2d+\Delta^-+\Delta^+},
 \qquad
 \omega_+=
   \frac{2A+\Delta^-}{2d+\Delta^-+\Delta^+}.
\]
They are strictly positive, sum to one, and satisfy
\[
 \omega_-(2A+\Delta^-)-\omega_+(2B+\Delta^+)=0.
\]
The expected regret under $\omega^*$ is strongly convex, so this first-order condition makes $\theta^{\MMR}$ its unique minimizer. Both support points have regret $V^{\MMR}$ at that report, and hence
$\operatorname{EVPI}(\omega^*)=V^{\MMR}$. For any prior $\pi$,
\[
 \operatorname{EVPI}(\pi)
 \leq\int f_\varepsilon(\theta^{\MMR})\,\pi(d\varepsilon)
 \leq V^{\MMR}.
\]
This proves that $\omega^*$ is least favorable and establishes \eqref{eq:two_state_value} directly. The argument uses continuity and compactness of the family and permits $\Delta(0)>0$.
\end{proof}
\section{Proofs for Section~\ref{sec:linear}}\label{app:linear}

\begin{proof}[Proof of Proposition~\ref{prop:linear}]
Measure the tolerance and the state in units of $\kappa^U$, $\lambda=\varepsilon/\kappa^U$ and
$\nu=\varepsilon_0/\kappa^U$, and regret in units of $(\kappa^U)^2$. By \eqref{eq:band_mid} the normalized midpoint is
$(m(\lambda\kappa^U)-\beta^*)/\kappa^U=\tfrac12(\lambda-\rho)_+$
and the normalized width in state $\nu$ is $\nu+\min\{\nu,\rho\}$, so by
\eqref{eq:regret}
\[
   R(\lambda;\nu)=d\,\bigl(d+\nu+\min\{\nu,\rho\}\bigr),\qquad d=\tfrac12\bigl|(\lambda-\rho)_+-(\nu-\rho)_+\bigr| .
\]

\emph{First phase, $\lambda\le\rho$.} Here $d=\tfrac12(\nu-\rho)_+$. Regret is zero for $\nu\le\rho$, and
for $\nu>\rho$ it is $\tfrac14(\nu-\rho)(3\nu+\rho)$, which increases in $\nu$. Its largest value is
$B:=\tfrac14(1-\rho)(3+\rho)$, at $\nu=1$, for every $\lambda\le\rho$. If $\rho=1$ only this phase
exists and regret is zero.

\emph{Second phase, $\lambda>\rho$.} For $\nu\le\rho$, $d=\tfrac12(\lambda-\rho)$ and
$R=\tfrac12(\lambda-\rho)\bigl(\tfrac12(\lambda-\rho)+2\nu\bigr)$, increasing in $\nu$. For
$\rho\le \nu\le\lambda$, $d=\tfrac12(\lambda-\nu)$ and $R=\tfrac14(\lambda-\nu)(\lambda+\nu+2\rho)$, decreasing
in $\nu$. Over $\nu\le\lambda$ the largest regret is therefore at $\nu=\rho$,
\[
   f(\lambda):=\tfrac14(\lambda-\rho)(\lambda+3\rho) .
\]
For $\nu\ge\lambda$, $d=\tfrac12(\nu-\lambda)$ and $R=\tfrac14(\nu-\lambda)(3\nu-\lambda+2\rho)$, increasing in
$\nu$, with largest value at $\nu=1$,
\[
   g(\lambda):=\tfrac14(1-\lambda)(3-\lambda+2\rho) .
\]
The largest regret of a tolerance in the second phase is $\max\{f(\lambda),g(\lambda)\}$.

\emph{The minimizer.} On $(\rho,1]$, $f$ is increasing and $g$ is decreasing, with $f(\rho)=0<g(\rho)=B$
and $f(1)>0=g(1)$ when $\rho<1$. Hence $\max\{f,g\}$ has a unique minimizer, the solution of $f=g$.
Expanding, $\lambda^2+2\rho\lambda-3\rho^2=\lambda^2-(4+2\rho)\lambda+3+2\rho$, so
$4(1+\rho)\lambda=3\rho^2+2\rho+3$, which is \eqref{eq:lambda_rho}. Moreover
$\lambda^{\MMR}(\rho)-\rho=(3+\rho)(1-\rho)/(4(1+\rho))>0$, and the value at the minimizer is
$g(\lambda^{\MMR})<g(\rho)=B$, so every tolerance in the first phase is strictly worse. The value is
$f(\lambda^{\MMR})$, which is the second line of \eqref{eq:theta_rho} after multiplying by
$(\kappa^U)^2$, and the report is $m(\varepsilon^{\MMR})=\beta^*+\tfrac12\kappa^U(\lambda^{\MMR}(\rho)-\rho)$.
\end{proof}

\begin{proof}[Proof of Proposition~\ref{prop:linear_n}]
\emph{Part (a).} Write $h_\varepsilon(a,l,u):=\tfrac12(\max\{a-\varepsilon,l\}+\min\{a+\varepsilon,u\})$,
so that $\hat m(\varepsilon)=h_\varepsilon(\hat\beta^*,\hat\beta^L,\hat\beta^U)$ and
$m(\varepsilon)=h_\varepsilon(\beta^*,\beta^L,\beta^U)$. The maximum and the minimum of two numbers
change by at most the largest change of the two, so
$|\hat m(\varepsilon)-m(\varepsilon)|\le M_n:=\max\{|\hat\beta^*-\beta^*|,|\hat\beta^L-\beta^L|,|\hat\beta^U-\beta^U|\}$
for every $\varepsilon$, and $\E[M_n^2]\le\operatorname{tr}\Sigma/n$. For $\beta\in[\beta^L,\beta^U]$,
\[
   \E\bigl[(\hat m(\varepsilon)-\beta)^2\bigr]-\bigl(m(\varepsilon)-\beta\bigr)^2
   =2\bigl(m(\varepsilon)-\beta\bigr)\E\bigl[\hat m(\varepsilon)-m(\varepsilon)\bigr]+\E\bigl[(\hat m(\varepsilon)-m(\varepsilon))^2\bigr],
\]
which is at most $c_n$ in absolute value, because $|m(\varepsilon)-\beta|\le\beta^U-\beta^L$ and
$\E|\hat m(\varepsilon)-m(\varepsilon)|\le(\operatorname{tr}\Sigma/n)^{1/2}$. Taking the maximum over
$\beta\in\mathcal I(\varepsilon_0)$ gives $|L_n(\varepsilon;\varepsilon_0)-L(\varepsilon;\varepsilon_0)|\le c_n$
for all $\varepsilon$ and $\varepsilon_0$. Taking the infimum over the
candidate tolerance gives
$|L_n^*(\varepsilon_0)-L_P^*(\varepsilon_0)|\leq c_n$,
because the population oracle midpoint is available at
$\varepsilon=\varepsilon_0$. Subtracting gives $|R_n-R|\le2c_n$. The same bound holds for the suprema over $\varepsilon_0$, and the
standard three comparison inequalities for uniformly perturbed optimization objectives, using
the bound $2c_n$, give \eqref{eq:lambda_n}.

For the rate, set $\lambda^*:=\lambda^{\MMR}(\rho)$ and
\[
 \bar R(\lambda):=\max_{\varepsilon_0}R(\lambda\kappa^U;\varepsilon_0).
\]
If $\lambda_n$ minimizes $\sup_{\varepsilon_0}R_n$ up to $o(n^{-1/2})$,
the same three inequalities give
\[
 \bar R(\lambda_n)\le\bar R(\lambda^*)+4c_n+o(n^{-1/2}).
\]
The previous proof gives
\[
 \bar R(\lambda)=
 \begin{cases}
  (\kappa^U)^2B,&0\le\lambda\le\rho,\\
  (\kappa^U)^2\max\{f(\lambda),g(\lambda)\},&\rho<\lambda\le1.
 \end{cases}
\]
The convex quadratics $f$ and $g$ satisfy
\[
 f'(\lambda^*)=\tfrac12(\lambda^*+\rho)>0,\qquad
 g'(\lambda^*)=-\tfrac12(2-\lambda^*+\rho)<0.
\]
Hence, for $\rho<\lambda\le1$,
\[
 \bar R(\lambda)-\bar R(\lambda^*)\ge
 (\kappa^U)^2\min\{f'(\lambda^*),|g'(\lambda^*)|\}\,|\lambda-\lambda^*|.
\]
Moreover, the strictly positive gap $(\kappa^U)^2B-\bar R(\lambda^*)$ excludes
$\lambda_n\le\rho$ for all sufficiently large $n$, because $c_n\to0$.
Consequently,
\[
 |\lambda_n-\lambda^*|
 \leq\frac{4c_n+o(n^{-1/2})}
 { (\kappa^U)^2\min\{f'(\lambda^*),-g'(\lambda^*)\}}
 =O(n^{-1/2}).
\]
This bound also covers $\Sigma=0$, when $c_n=0$ but the permitted optimization error need not vanish identically.

\emph{Part (b).} Write $\theta^{\MMR}=\beta^*+G(\kappa^L,\kappa^U)$ with
\[
   G(\kappa^L,\kappa^U):=\frac{(3\kappa^U+\kappa^L)(\kappa^U-\kappa^L)}{8(\kappa^U+\kappa^L)},
\]
which is \eqref{eq:theta_rho} with $\rho=\kappa^L/\kappa^U$. With $S:=\kappa^U+\kappa^L$,
\[
   \frac{\partial G}{\partial\kappa^U}=\frac{3(\kappa^U)^2+6\kappa^U\kappa^L-(\kappa^L)^2}{8S^2},
   \qquad
   \frac{\partial G}{\partial\kappa^L}=-\frac{5(\kappa^U)^2+2\kappa^U\kappa^L+(\kappa^L)^2}{8S^2}.
\]
Since $\kappa^L=\beta^*-\beta^L$ and $\kappa^U=\beta^U-\beta^*$, the derivatives of $\theta^{\MMR}$
with respect to $\beta^L$, $\beta^U$ and $\beta^*$ are $-\partial G/\partial\kappa^L$,
$\partial G/\partial\kappa^U$ and
\[
   1+\frac{\partial G}{\partial\kappa^L}-\frac{\partial G}{\partial\kappa^U}
   =1-\frac{8(\kappa^U)^2+8\kappa^U\kappa^L}{8S^2}=1-\frac{\kappa^U}{S}=\frac{\rho}{1+\rho}.
\]
Dividing the numerators and denominators of the first two by $(\kappa^U)^2$ gives the weights
\eqref{eq:weights_rho}. They are nonnegative for $\rho\in[0,1]$, since $3+6\rho-\rho^2>0$ there, and
their sum is one. The map $(\beta^*,\beta^L,\beta^U)\mapsto\beta^*+G(\beta^*-\beta^L,\beta^U-\beta^*)$ is
continuously differentiable wherever $\beta^U>\beta^L$, which holds at the true values, and the delta
method gives \eqref{eq:theta_clt}. The condition $\rho<1$ ensures that the labelling
$\kappa^L\le\kappa^U$ used in \eqref{eq:theta_hat} is the correct one with probability approaching one.

It remains to check the feasible convention. Since $\beta^U-\beta^L>0$,
ordering the estimated terminal endpoints changes nothing with probability
approaching one. At $0<\rho<1$, the benchmark also lies strictly inside
the terminal interval, so its projection is inactive with probability
approaching one. At $\rho=0$, put $a=\hat\beta^*$, $l=\hat\beta^L$,
and $u=\hat\beta^U$. The algebraic report on the right-directed branch is
\[
 F(a,l,u)=\frac{5l+3u}{8}+\frac{(a-l)^2}{2(u-l)}.
\]
With probability approaching one, the only possible projection of the
benchmark is $a\mapsto\max\{a,l\}$. Its effect on $F$ is at most
$(a-l)^2/\{2(u-l)\}=O_P(n^{-1})$ because $a-l=O_P(n^{-1/2})$.
The feasible report and the algebraic report therefore have the same
root-$n$ limit.
\end{proof}
\section{Constructing Sensitivity Families}\label{sec:duality}

The main text takes the sensitivity family as given. This appendix constructs the family from a potential-outcomes model and the observed-data distribution $P$. The model has finitely many treatment-response types and unrestricted potential-outcome distributions, as in \citet{NavjeevanPintoSantos2023} and \citet{BaiEtAl2025}. A scalar budget bounds the population share violating one benchmark restriction. The resulting sharp intervals supply the midpoints and widths used in population regret. We derive an exact reduction for a linear numerator in the sample-selection model of \citet{Lee2009}; it requires neither a finite outcome support nor a point-identified benchmark.

\subsection{Potential outcomes, latent heterogeneity, and observable compatibility}\label{sec:latent}
\paragraph{Potential outcomes.}
Let the randomized instrument or assignment $Z$ have finite support $\mathcal Z$, and let the realized treatment $D$ take values in a finite set $\mathcal D$. Each unit has potential treatment choices $D(z)$, $z\in\mathcal Z$, and potential outcomes $Y(d)$, $d\in\mathcal D$. The realized treatment and outcome obey exclusion and consistency: $D=D(Z)$ and $Y=Y(D)$. The outcome space $\mathcal Y\subseteq\mathbb R$ may be an interval and may have infinitely many points. Sample selection is covered by additionally observing an indicator $S(z)$ and observing $Y(z)$ only if $S(z)=1$; the relevant observation map is then $(S(z),Y(z)\mathbf1\{S(z)=1\})$, with an explicit missing-value indicator.

\paragraph{Unobservables and response types.}
The latent heterogeneity comprises the vector of potential outcomes together with the treatment- or selection-response pattern $T$. We maintain that $T$ takes values in a \emph{finite} list $\mathcal T=\{t_1,\ldots,t_J\}$ of permitted response types. Write $q_j=Q(T=t_j)$, so that $q=(q_1,\ldots,q_J)^\top$ is a probability vector. Conditional on $T=t_j$, the vector of potential outcomes has an otherwise unrestricted law $H_j$ on $\mathcal Y^{|\mathcal D|}$. Thus the full unknown latent law is $Q=\sum_j q_j(\delta_{t_j}\otimes H_j)$. \emph{Only its type-share component $q$ is finite-dimensional}: the $H_j$ remain distributions of possibly continuously supported outcomes. We do not impose independence of different potential outcomes within a type. This freedom to couple the potential-outcome marginals is used in the sharpness arguments below.

\begin{assumption}[Finite response-type support]\label{ass:response_types}
The treatment or selection response pattern $T$ belongs to a known finite set $\mathcal T=\{t_1,\ldots,t_J\}$ almost surely. Potential outcomes have the stated Borel support and, for the targets considered below, finite first moments. Conditional laws of potential outcomes given a type are otherwise unrestricted unless explicitly stated.
\end{assumption}

\begin{assumption}[Instrument exogeneity and consistency]\label{ass:instrument_exog}
$Z$ is independent of the full latent vector of potential outcomes and response types. The observed variables are the images of that vector under the specified arm-specific observation maps $T_z$.
\end{assumption}

\paragraph{Mapping the latent distribution to the observables.}
Let $P_z$ denote the observed conditional law of the outcome and treatment (and, in a selection model, the selection indicator) given $Z=z$. Exogeneity and consistency imply
\begin{equation}\label{eq:compatible}
(T_z)_\#Q=P_z,\qquad z\in\mathcal Z.
\end{equation}
For a treatment-response type $t_j$, define $H_{j,d}$ as the marginal law of $Y(d)$ under $H_j$. Then, for every Borel $B\subseteq\mathcal Y$ and treatment $d$,
\begin{equation}\label{eq:type_to_observables}
 P(Y\in B,D=d\mid Z=z)
 =\sum_{j:t_j(z)=d}q_j H_{j,d}(B).
\end{equation}
In a selection model the corresponding equation is
$P(Y\in B,S=1\mid Z=z)=\sum_{j:t_j(z)=1}q_jH_{j,z}(B)$.
In particular, the \emph{treatment-choice margins alone} impose a finite matrix equation:
\begin{equation}\label{eq:choice_matrix}
 A^D q=p^D,\qquad
 A^D_{(z,d),j}=\mathbf1\{t_j(z)=d\},\qquad
 p^D_{z,d}=P(D=d\mid Z=z).
\end{equation}
Equation~\eqref{eq:choice_matrix} is the finite restriction on the type-share vector $q$.
The additional full-outcome compatibility equations~\eqref{eq:type_to_observables} involve the unknown \emph{measures} $q_jH_{j,d}$.
These are \emph{equalities of measures}, not merely matching conditions at finitely many outcome values. When $\mathcal Y$ is infinite, the unknown quantities $q_jH_{j,d}(B)$ range over finite measures. A matrix with only the $J$ columns of treatment types cannot reproduce the full observed-outcome distributions without these measures.

\paragraph{One scalar sensitivity restriction.}
Let $\mathcal V\subseteq\mathcal T$ identify the response patterns violating one benchmark shape or compliance restriction, and put $b_j=\mathbf1\{t_j\in\mathcal V\}$. The \emph{only relaxed restriction} is
\begin{equation}\label{eq:single_budget}
 Q(T\in\mathcal V)=b^\top q\leq\varepsilon,
 \qquad \varepsilon\in[0,\overline\varepsilon].
\end{equation}
The limit is an upper bound on the violating population share, not an assertion that exactly $\varepsilon$ of the population violates the assumption. The model may be refuted for sufficiently small budgets; all identification statements below apply on the nonempty feasible budget domain.

\subsection{Infinite-dimensional sharp-bound programs}\label{sec:measure_duality}
Define
\begin{equation}\label{eq:feasible_Q}
\mathcal Q_\varepsilon(P)=\{Q:\ (T_z)_\#Q=P_z\ \forall z,\quad Q(T\in\mathcal V)\le\varepsilon,\ Q\text{ satisfies Assumptions~\ref{ass:response_types}--\ref{ass:instrument_exog}}\}.
\end{equation}
For an integrable linear functional $g$ of the latent vector, the sharp endpoints are
\begin{equation}\label{eq:po_endpoints}
 \beta_L(\varepsilon)=\inf_{Q\in\mathcal Q_\varepsilon(P)}\int g\,dQ,
 \qquad\beta_U(\varepsilon)=\sup_{Q\in\mathcal Q_\varepsilon(P)}\int g\,dQ.
\end{equation}
For a principal-stratum parameter with numerator $g$ and indicator denominator $h=\mathbf1\{T\in\mathcal C\}$, the endpoints are instead
\begin{equation}\label{eq:po_ratio_endpoints}
 \beta_L(\varepsilon)=\inf_{Q\in\mathcal Q_\varepsilon(P)}
 \frac{\int g\,dQ}{\int h\,dQ},\qquad
 \beta_U(\varepsilon)=\sup_{Q\in\mathcal Q_\varepsilon(P)}
 \frac{\int g\,dQ}{\int h\,dQ}.
\end{equation}
For the ratio we require $\inf_{Q\in\mathcal Q_\varepsilon(P)}\int h\,dQ>0$ over the budgets being analyzed. These programs are infinite-dimensional when the $H_j$ are unrestricted distributions, despite the finite type-share vector $q$. Without additional structure, measure duality produces \emph{functions} of observed outcomes rather than a finite collection of linear-programming coefficients. In Appendix~\ref{app:section4_proofs} we state the full measure dual and explain the additional structure behind the exact finite-dimensional reductions.

\subsection{Example: sample selection, a linear numerator}\label{sec:case_lee}
In a randomized study let $Z\in\{0,1\}$ be assigned treatment. There are potential selection indicators $S(0),S(1)\in\{0,1\}$ and outcomes $Y(0),Y(1)\in\mathcal Y$. The outcome is observed only if $S(Z)=1$. The four latent selection types are $T=(S(0),S(1))\in\{00,01,10,11\}$. Let $A=\{T=11\}$ denote the always-selected stratum. The benchmark Lee selection-monotonicity condition rules out the type $10$; we relax precisely this exclusion, maintaining randomized assignment:
\begin{equation}\label{eq:lee_budget}
 Q(S(0)=1,S(1)=0)\le\varepsilon.
\end{equation}
Let $\mu_z(B)=P(S=1,Y\in B\mid Z=z)$ be the observed \emph{subprobability outcome measure}, and $s_z=\mu_z(\mathcal Y)$ the selected fraction in arm $z$. Write $x=Q(A)$. From the two observed selection rates and \eqref{eq:lee_budget} alone,
\begin{equation}\label{eq:lee_share}
 x\in\mathcal X_\varepsilon=[x_-(\varepsilon),x_+],\quad
 x_-(\varepsilon)=\max\{0,s_0+s_1-1,s_0-\varepsilon\},\quad x_+=\min\{s_0,s_1\}.
\end{equation}
The four selection probabilities are $q_{11}=x$, $q_{10}=s_0-x$, $q_{01}=s_1-x$, and $q_{00}=1-s_0-s_1+x$. Thus \eqref{eq:lee_share} includes every nonnegativity restriction and follows from the single budget \eqref{eq:lee_budget}.

We focus on the \emph{linear Lee-type numerator}
\begin{equation}\label{eq:lee_target}
 N_1(Q)=E_Q[Y(1)\mathbf1\{A\}]
 =\int_{\{A\}}y(1)\,Q(du).
\end{equation}
The familiar Lee \emph{conditional} mean is $E[Y(1)\mid A]=N_1(Q)/x$ and is a ratio; we use the unnormalized numerator here, which is a linear target. We also distinguish $N_1$ from the whole-population mean $E[Y(1)]$, discussed below.

At a fixed $x$, the observed treated-selected measure $\mu_1$ must be partitioned between always-selected and treatment-only-selected individuals. Hence the $Y(1)$ measure assigned to $A$ is any $0\le\nu\le\mu_1$ with $\nu(\mathcal Y)=x$. Put
\begin{equation}\label{eq:trimming_totals}
 \mathsf T_L(\mu,x)=\inf_{0\le\nu\le\mu,\,\nu(\mathcal Y)=x}\int y\,\nu(dy),\qquad
 \mathsf T_U(\mu,x)=\sup_{0\le\nu\le\mu,\,\nu(\mathcal Y)=x}\int y\,\nu(dy).
\end{equation}
Their scalar cutoff duals, valid with continuous outcomes and with atoms, are
\begin{equation}\label{eq:trimming_duals}
 \begin{aligned}
 \mathsf T_L(\mu,x)&=\sup_{k\in\mathbb R}\{kx-\int(k-y)_+\,\mu(dy)\},\\
 \mathsf T_U(\mu,x)&=\inf_{k\in\mathbb R}\{kx+\int(y-k)_+\,\mu(dy)\}.
 \end{aligned}
\end{equation}
At fixed $x$, these are infinite-dimensional submeasure optimization problems, replaced by \emph{one scalar cutoff price}. The outer optimization over $x$ is also scalar.

\paragraph{The whole-population mean.}
Suppose instead that the target is $E[Y(1)]$ and that $Y(1)$ lies in the known interval $[\underline y,\overline y]$. Without restrictions on missing outcomes, its sharp bounds are
\begin{equation}\label{eq:lee_unconditional}
 E[Y(1)]\in\left[\int y\,\mu_1(dy)+(1-s_1)\underline y,\quad
                  \int y\,\mu_1(dy)+(1-s_1)\overline y\right].
\end{equation}
These bounds do not depend on $\varepsilon$: monotone \emph{selection}, without outcome restrictions on the unselected, does not identify the missing $Y(1)$ values. The Lee-type trimming mechanism is informative for the always-selected stratum, not for an unrestricted whole-population mean. This distinction is essential for a sharp example.

\subsection{Reduction theorem}\label{sec:reduction_theorem}
\begin{theorem}[Exact continuous-outcome reduction]\label{thm:section4_reduction}
Maintain Assumptions~\ref{ass:response_types}--\ref{ass:instrument_exog} and the single scalar restriction \eqref{eq:single_budget}, in the form \eqref{eq:lee_budget}. Assume that $\mu_1$ has a finite first moment and that the share interval $\mathcal X_\varepsilon$ is nonempty. Then the sharp bounds for $N_1(Q)$ are attained and satisfy
\begin{equation}\label{eq:lee_sharp}
 N_{1,L}(\varepsilon)=\min_{x\in\mathcal X_\varepsilon}\mathsf T_L(\mu_1,x),\qquad
 N_{1,U}(\varepsilon)=\max_{x\in\mathcal X_\varepsilon}\mathsf T_U(\mu_1,x).
\end{equation}
The trimming totals are given by the one-scalar duals \eqref{eq:trimming_duals}. These bounds remain exact for continuously supported outcomes.
\end{theorem}

The duality argument and the constructive sharpness proof are in Appendix~\ref{app:section4_proofs}. The reduction is finite-dimensional in the number of optimization variables that remain after integrals against the observed measures are evaluated, not in the number of values of $Y$.

\paragraph{The cutoff-price program.}
The lower bound in Theorem~\ref{thm:section4_reduction} is
\[
 \min_{x\in\mathcal X_\varepsilon}\ \sup_{k\in\mathbb R}
 \{kx-\int(k-y)_+\mu_1(dy)\}.
\]
Its two scalar variables are the always-selected share and one quantile cutoff price.

\subsection{The theorem in action}\label{sec:case_applications}
\paragraph{Lee numerator: directional movement from a partially identified benchmark.}
Suppose $Y(1)$ is nonnegative, $0<s_0<s_1<1$, and the conditional distribution of $Y$ given $Z=1,S=1$ is nondegenerate. Write $F_1$ for this observed distribution and $Q_1$ for its quantile function. Nonnegativity makes both trimming totals $\mathsf T_L(\mu_1,x)$ and $\mathsf T_U(\mu_1,x)$ nondecreasing in $x$. Theorem~\ref{thm:section4_reduction} therefore places the lower endpoint at the smallest feasible always-selected share and the upper endpoint at the largest:
\begin{equation}\label{eq:lee_nonnegative_application}
 \begin{aligned}
 N_{1,L}(\varepsilon)
 &=\mathsf T_L\bigl(\mu_1,x_-(\varepsilon)\bigr)
 =s_1\int_0^{x_-(\varepsilon)/s_1}Q_1(u)\,du,\\
 N_{1,U}(\varepsilon)
 &=\mathsf T_U(\mu_1,x_+)
 =s_1\int_{1-x_+/s_1}^1Q_1(u)\,du.
 \end{aligned}
\end{equation}
At the benchmark, $x_-(0)=x_+=s_0$. Its width is
\begin{equation}\label{eq:lee_benchmark_width}
 \Delta(0)
 =s_1\left\{\int_{1-s_0/s_1}^1Q_1(u)\,du
              -\int_0^{s_0/s_1}Q_1(u)\,du\right\}>0.
\end{equation}
The strict inequality follows from the nondegeneracy of $F_1$ and $s_0/s_1\in(0,1)$. Even with selection monotonicity, the observed treated-selected population leaves uncertainty about which individuals are always selected.

As the budget increases, $x_-(\varepsilon)$ falls until the remaining selection-rate restrictions bind. The lower endpoint in \eqref{eq:lee_nonnegative_application} can therefore fall while the upper endpoint remains fixed. On the range $0<\varepsilon<\min\{s_0,1-s_1\}$, where $x_-(\varepsilon)=s_0-\varepsilon$, the derivatives at points of differentiability are
\begin{equation}\label{eq:lee_directional_application}
 m'(\varepsilon)
 =-\frac12 Q_1\left(\frac{s_0-\varepsilon}{s_1}\right),
 \qquad
 \Delta'(\varepsilon)
 =Q_1\left(\frac{s_0-\varepsilon}{s_1}\right).
\end{equation}
Whenever this quantile is positive, the interval widens and its midpoint moves downward. The observed outcome distribution thus determines the directional information available for point reporting, although $\Delta(0)>0$.
\section{Duality and Proof of the Reduction}\label{app:section4_proofs}

\subsection{The full measure dual and its limits}\label{app:measure_dual}
We first make precise what would be needed to replace the unknown latent law by a dual. Suppose for this paragraph that $\mathcal U$ and the observable spaces are compact metric spaces, $g$ and the maps $T_z$ are continuous, and $\mathbf1_{\mathcal V}$ is continuous as a function of the latent response type. For $\varphi_z\in C(\mathcal O_z)$ and $\lambda\ge0$, the upper endpoint in \eqref{eq:po_endpoints} admits the representation
\begin{equation}\label{eq:po_measure_dual}
\begin{split}
\beta_U(\varepsilon)=\inf_{\lambda\ge0,\,\varphi_z\in C(\mathcal O_z)}
&\left\{\sum_z\int\varphi_z\,dP_z+\lambda\varepsilon:\right.\\
&\left.\sum_z\varphi_z(T_z(u))+\lambda\mathbf1_{\mathcal V}(u)\ge g(u)
\quad\text{for every }u\in\mathcal U\right\}.
\end{split}
\end{equation}
The lower bound equals minus the corresponding upper-bound dual with $g$ replaced by $-g$. These are \emph{functional} duals: the prices $\varphi_z$ depend on observed outcomes and are not finite vectors when those outcomes are continuously distributed. Equality of primal and dual values follows from the convex minimax theorem applied to the compact convex set of probability laws $Q$ and the Lagrangian
\[
\int g\,dQ+\sum_z\left(\int\varphi_z\,dP_z-\int\varphi_z(T_z(u))\,Q(du)\right)
+\lambda\left(\varepsilon-Q(\mathcal V)\right).
\]
Taking the infimum over the unrestricted $\varphi_z$ forces all observed measure equalities; the infimum over $\lambda\ge0$ forces the share bound. In the reverse order, the supremum over probability laws gives
\[
 \sum_z\int\varphi_z\,dP_z+\lambda\varepsilon+s,
 \qquad
 s=\max_{u\in\mathcal U}
 \left\{g(u)-\sum_z\varphi_z(T_z(u))-\lambda\mathbf1_{\mathcal V}(u)\right\}.
\]
Add the constant $s$ to any one unrestricted price function $\varphi_z$.
Since $P_z$ has total mass one, this absorbs $s$ into the dual objective
and enforces the pointwise inequality in \eqref{eq:po_measure_dual}.
Conversely, prices satisfying that inequality have $s\leq0$, which gives
the same infimum. Compactness secures primal attainment; the dual infimum need not be attained. The sample-selection reduction below does not require compact outcome supports, only integrability, because its duality can be proved directly for submeasures.

\subsection{A trimming lemma}\label{app:trimming}

\begin{lemma}[Trimming]\label{lem:trimming}
Let $\mu$ be a finite Borel measure on $\mathbb R$ with $\int|y|\,\mu(dy)<\infty$, let
$M:=\mu(\mathbb R)$ and let $x\in[0,M]$. Define $\mathsf T_L(\mu,x)$ and $\mathsf T_U(\mu,x)$ by
\eqref{eq:trimming_totals}.
\begin{enumerate}
\item[\textup{(i)}] For every measure $\nu$ with $0\le\nu\le\mu$ and $\nu(\mathbb R)=x$, and every
$k\in\mathbb R$,
\[
 kx-\int(k-y)_+\,\mu(dy)\ \le\ \int y\,\nu(dy)\ \le\ kx+\int(y-k)_+\,\mu(dy).
\]
\item[\textup{(ii)}] The infimum and the supremum in \eqref{eq:trimming_totals} are attained.
\item[\textup{(iii)}] The dual representations \eqref{eq:trimming_duals} hold.
\item[\textup{(iv)}] The function $x\mapsto\mathsf T_L(\mu,x)$ is convex and continuous on $[0,M]$,
and $x\mapsto\mathsf T_U(\mu,x)$ is concave and continuous on $[0,M]$.
\end{enumerate}
\end{lemma}

\begin{proof}
\emph{Part (i).} Since $0\le\nu\le\mu$, the Radon--Nikodym theorem gives a measurable
$w$ with $0\le w\le1$ and $\nu(dy)=w(y)\,\mu(dy)$. Then $\int w\,d\mu=x$ and
\[
 \int y\,\nu(dy)-kx=\int(y-k)\,w(y)\,\mu(dy).
\]
Because $-(k-y)_+\le(y-k)\,w\le(y-k)_+$ pointwise for $0\le w\le1$, integrating against $\mu$ gives
both inequalities. All integrals are finite because $\int|y|\,d\mu<\infty$.

\emph{Parts (ii) and (iii), lower total.} By part (i),
$\mathsf T_L(\mu,x)\ge\sup_k\{kx-\int(k-y)_+\,d\mu\}$. We exhibit a feasible $\nu$ whose total equals
this supremum, in three cases.

\emph{Case $0<x<M$.} Let $k^*:=\inf\{k:\mu((-\infty,k])\ge x\}$, which is finite, and note that
$\mu((-\infty,k^*))\le x\le\mu((-\infty,k^*])$. Choose $c\in[0,1]$ with
$\mu((-\infty,k^*))+c\,\mu(\{k^*\})=x$, and set
$w^*:=\mathbf 1\{y<k^*\}+c\,\mathbf 1\{y=k^*\}$ and $\nu_L:=w^*\mu$. Then $\nu_L$ is feasible, and
since $(y-k^*)\,w^*(y)=-(k^*-y)_+$ for every $y$,
\[
 \int y\,\nu_L(dy)=k^*x-\int(k^*-y)_+\,\mu(dy).
\]
Hence $\nu_L$ attains the infimum, $k^*$ attains the supremum, and the two are equal.

\emph{Case $x=0$.} The only feasible measure is $\nu=0$, with total $0$. For the dual,
$-\int(k-y)_+\,d\mu\le0$ for every $k$, and it converges to $0$ as $k\to-\infty$ by dominated
convergence, so the supremum is $0$.

\emph{Case $x=M$.} The only feasible measure is $\nu=\mu$, with total $\int y\,d\mu$. For the dual,
$kM-\int(k-y)_+\,d\mu=\int\min\{k,y\}\,\mu(dy)$, which increases to $\int y\,d\mu$ as $k\to\infty$ by
monotone convergence.

\emph{Parts (ii) and (iii), upper total.} Let $\tilde\mu$ be the image of $\mu$ under $y\mapsto-y$.
Then $\mathsf T_U(\mu,x)=-\mathsf T_L(\tilde\mu,x)$, and the statements for the upper total follow
from those for the lower total applied to $\tilde\mu$, with cutoff $-k$.

\emph{Part (iv).} By part (iii), $\mathsf T_L(\mu,\cdot)$ is a pointwise supremum of affine functions
of $x$, so it is convex and lower semicontinuous on $[0,M]$; it is finite by part (ii). A finite convex
function on a compact interval is continuous on the interior and upper semicontinuous at the
endpoints, so $\mathsf T_L(\mu,\cdot)$ is continuous on $[0,M]$. The statement for
$\mathsf T_U(\mu,\cdot)=-\mathsf T_L(\tilde\mu,\cdot)$ follows.
\end{proof}

The proof shows that the lower total is the integral of $y$ over the lowest $x$ units of the mass of
$\mu$, with a fractional share of an atom at the cutoff if needed. If $M>0$ and $Q_\mu$ is the quantile
function of the probability measure $\mu/M$, this is
\[
 \mathsf T_L(\mu,x)=M\int_0^{x/M}Q_\mu(v)\,dv,
 \qquad
 \mathsf T_U(\mu,x)=M\int_{1-x/M}^1Q_\mu(v)\,dv.
\]

\subsection{Proof of Theorem~\ref{thm:section4_reduction}}\label{app:lee_proof}

Throughout, $\mathcal Q_\varepsilon(P)$ is the set of laws $Q$ of
$U=(S(0),S(1),Y(0),Y(1))$ on $\{0,1\}^2\times\mathcal Y^2$ that satisfy
\begin{equation}\label{eq:lee_compat}
 Q\{S(z)=1,\ Y(z)\in B\}=\mu_z(B)\qquad\text{for every Borel }B\subseteq\mathcal Y\text{ and }z\in\{0,1\},
\end{equation}
and the budget \eqref{eq:lee_budget}. Condition \eqref{eq:lee_compat} is the compatibility
requirement \eqref{eq:type_to_observables} for this design: with $Z$ independent of $U$, it states that
$Q$ reproduces the observed law of $(S,\,Y\mathbf 1\{S=1\})$ in each arm. We extend $\mu_1$ to
$\mathbb R$ by $\mu_1(\mathbb R\setminus\mathcal Y)=0$. The sharp endpoints are
$N_{1,L}(\varepsilon)=\inf_{Q\in\mathcal Q_\varepsilon(P)}N_1(Q)$ and
$N_{1,U}(\varepsilon)=\sup_{Q\in\mathcal Q_\varepsilon(P)}N_1(Q)$.

\begin{proof}[Proof of Theorem~\ref{thm:section4_reduction}]
Write $q_{ab}:=Q\{S(0)=a,S(1)=b\}$ for the type shares of a law $Q$, and $x:=q_{11}$.

\emph{Step 1: the type shares are determined by $x$, and $x\in\mathcal X_\varepsilon$.}
Let $Q\in\mathcal Q_\varepsilon(P)$. Taking $B=\mathcal Y$ in \eqref{eq:lee_compat} gives
$q_{10}+q_{11}=s_0$ and $q_{01}+q_{11}=s_1$, and the shares sum to one. Hence
\begin{equation}\label{eq:lee_type_shares}
 q_{10}=s_0-x,\qquad q_{01}=s_1-x,\qquad q_{00}=1-s_0-s_1+x .
\end{equation}
The four shares are nonnegative if and only if
$\max\{0,s_0+s_1-1\}\le x\le\min\{s_0,s_1\}$, and the budget $q_{10}\le\varepsilon$ holds if and only
if $x\ge s_0-\varepsilon$. Together these are $x\in\mathcal X_\varepsilon$, which is
\eqref{eq:lee_share}.

\emph{Step 2: every feasible law gives a feasible trimming measure.}
Let $Q\in\mathcal Q_\varepsilon(P)$ and define the measure
$\nu(B):=Q\{S(0)=1,S(1)=1,\ Y(1)\in B\}$ on $\mathcal Y$. Then $\nu\ge0$ and
$\nu(\mathcal Y)=x$. Because $\{S(0)=1,S(1)=1\}\subseteq\{S(1)=1\}$, \eqref{eq:lee_compat} gives
$\nu(B)\le\mu_1(B)$ for every $B$. Since $\mu_1$ has a finite first moment, so does $\nu$, and
\[
 N_1(Q)=\E_Q\bigl[Y(1)\mathbf 1\{S(0)=1,S(1)=1\}\bigr]=\int y\,\nu(dy).
\]
By the definition \eqref{eq:trimming_totals} and Step 1,
\begin{equation}\label{eq:lee_outer}
 \inf_{x'\in\mathcal X_\varepsilon}\mathsf T_L(\mu_1,x')\ \le\ \mathsf T_L(\mu_1,x)\ \le\ N_1(Q)\ \le\
 \mathsf T_U(\mu_1,x)\ \le\ \sup_{x'\in\mathcal X_\varepsilon}\mathsf T_U(\mu_1,x').
\end{equation}

\emph{Step 3: every feasible trimming measure comes from a feasible law.}
Fix $x\in\mathcal X_\varepsilon$ and a measure $\nu$ with $0\le\nu\le\mu_1$ and
$\nu(\mathcal Y)=x$. We construct $Q\in\mathcal Q_\varepsilon(P)$ with $q_{11}=x$ and
$N_1(Q)=\int y\,\nu(dy)$. Define the shares by \eqref{eq:lee_type_shares}; they are nonnegative, sum to
one and satisfy $q_{10}\le\varepsilon$ because $x\in\mathcal X_\varepsilon$. Since $x\le s_0$, there
is a measure $\nu_0$ with $0\le\nu_0\le\mu_0$ and $\nu_0(\mathcal Y)=x$; take
$\nu_0=(x/s_0)\mu_0$ if $s_0>0$ and $\nu_0=0$ otherwise. Fix a point $y^\circ\in\mathcal Y$. Let $Q$
be the mixture over the four types, with weights $q_{ab}$, of the following conditional laws of
$(Y(0),Y(1))$, where a type of zero share is omitted:
\begin{center}
\begin{tabular}{lll}
type $11$: & $Y(0)\sim\nu_0/x$ and $Y(1)\sim\nu/x$, & independent;\\
type $01$: & $Y(0)=y^\circ$ and $Y(1)\sim(\mu_1-\nu)/(s_1-x)$; &\\
type $10$: & $Y(0)\sim(\mu_0-\nu_0)/(s_0-x)$ and $Y(1)=y^\circ$; &\\
type $00$: & $Y(0)=Y(1)=y^\circ$. &
\end{tabular}
\end{center}
Each displayed law is a probability measure on $\mathcal Y$, because $\mu_1-\nu$ and $\mu_0-\nu_0$
are nonnegative with masses $s_1-x$ and $s_0-x$. For every Borel $B$,
\begin{align*}
 Q\{S(1)=1,Y(1)\in B\}&=\nu(B)+(\mu_1-\nu)(B)=\mu_1(B),\\
 Q\{S(0)=1,Y(0)\in B\}&=\nu_0(B)+(\mu_0-\nu_0)(B)=\mu_0(B),
\end{align*}
so \eqref{eq:lee_compat} holds, and $Q\{S(0)=1,S(1)=0\}=s_0-x\le\varepsilon$. Hence
$Q\in\mathcal Q_\varepsilon(P)$. By construction $Q\{S(0)=1,S(1)=1,Y(1)\in B\}=\nu(B)$, so
$N_1(Q)=\int y\,\nu(dy)$.

\emph{Step 4: the endpoints and their attainment.}
Steps 2 and 3 show that the set of values $\{N_1(Q):Q\in\mathcal Q_\varepsilon(P)\}$ equals
\[
 \Bigl\{\int y\,\nu(dy):\ x\in\mathcal X_\varepsilon,\ 0\le\nu\le\mu_1,\ \nu(\mathcal Y)=x\Bigr\}.
\]
Taking the infimum and the supremum over $\nu$ for each $x$, and then over $x$,
\[
 N_{1,L}(\varepsilon)=\inf_{x\in\mathcal X_\varepsilon}\mathsf T_L(\mu_1,x),\qquad
 N_{1,U}(\varepsilon)=\sup_{x\in\mathcal X_\varepsilon}\mathsf T_U(\mu_1,x).
\]
The interval $\mathcal X_\varepsilon$ is nonempty and compact, and it is contained in
$[0,s_1]=[0,\mu_1(\mathbb R)]$. By Lemma~\ref{lem:trimming}\textup{(iv)} the two trimming totals are
continuous on it, so the outer infimum and supremum are attained, at shares $x_L$ and $x_U$. By
Lemma~\ref{lem:trimming}\textup{(ii)} the inner extrema at those shares are attained by measures
$\nu_L$ and $\nu_U$, and Step 3 turns each into a law in $\mathcal Q_\varepsilon(P)$ that attains the
endpoint. This proves \eqref{eq:lee_sharp}. The dual representations are
Lemma~\ref{lem:trimming}\textup{(iii)}. No step uses a finite or discrete outcome space.
\end{proof}

\paragraph{The whole-population mean.}
Suppose $Y(1)\in[\underline y,\overline y]$ and the target is $\E_Q[Y(1)]$. For every
$Q\in\mathcal Q_\varepsilon(P)$, \eqref{eq:lee_compat} gives
$\E_Q[Y(1)\mathbf 1\{S(1)=1\}]=\int y\,\mu_1(dy)$, and the remaining mass $1-s_1$ has
$Y(1)\in[\underline y,\overline y]$, which gives the bounds \eqref{eq:lee_unconditional}. They are
attained by the law of Step 3 with the value $y^\circ$ assigned to $Y(1)$ in the types $10$ and $00$
replaced by $\underline y$ or $\overline y$. The budget does not enter.

\subsection{Finite linear programs for finite outcomes}\label{app:finite_lp}
If $\mathcal Y=\{y_1,\ldots,y_K\}$ is finite, each column of a full latent-type matrix specifies a treatment response pattern \emph{and} a tuple of potential outcomes. Let its probability vector be $v\ge0$, and define observed-cell matrix $A$, observed-cell probability vector $p$, violation indicator $b$, linear target coefficients $g$, and principal-stratum indicator $h$. Then $Av=p$ enforces \emph{all} observed outcome-by-treatment-by-arm cell equalities. The single scalar restriction is $b^\top v\le\varepsilon$.

\begin{proposition}[Finite outcome programs]\label{thm:finite_dual}
For nonempty feasible sets, the sharp linear endpoints obey
\begin{equation}\label{eq:latent_dual}
\begin{aligned}
 \beta_U(\varepsilon)&=\max\{g^\top v:Av=p,\ b^\top v\le\varepsilon,\ v\ge0\}\\
 &=\min_{\phi\in\R^{\dim p},\,\lambda\ge0}\{p^\top\phi+\varepsilon\lambda:A^\top\phi+\lambda b\ge g\},\\
 \beta_L(\varepsilon)&=-\min_{\phi\in\R^{\dim p},\,\lambda\ge0}\{p^\top\phi+\varepsilon\lambda:A^\top\phi+\lambda b\ge -g\}.
\end{aligned}
\end{equation}
Here $\phi$ is unrestricted. If $h^\top v$ is bounded below by a strictly positive constant on the feasible set, the sharp upper endpoint for the fractional target $g^\top v/(h^\top v)$ equals the LP
\[
 \max_{w\ge0,\gamma\ge0}g^\top w\quad\mathrm{s.t.}\quad Aw=p\gamma,\quad h^\top w=1,\quad b^\top w\le\varepsilon \gamma;
\]
minimize the same objective for the lower endpoint. Linear upper and lower value functions are piecewise affine on their feasible budget interval. These programs require a finite outcome support.
\end{proposition}
\begin{proof}
The primal feasible set is a closed subset of a finite simplex and is compact. Standard finite LP duality yields \eqref{eq:latent_dual} and primal and dual attainment. A finite LP value as a function of its scalar right-hand side is piecewise affine. For the ratio, put $\gamma=1/(h^\top v)$ and $w=\gamma v$. Then $Aw=p\gamma$, $h^\top w=1$, $b^\top w\le\varepsilon \gamma$ and the objective equals $g^\top w$. Conversely normalization of the observed arm probabilities gives $\mathbf1^\top w=\gamma$; $h^\top w=1$ forces $\gamma>0$, hence $v=w/\gamma$ is a compatible feasible probability vector. The transformation is exact.
\end{proof}

At interior differentiability points, the linear upper and lower violation
multipliers $\lambda_U,\lambda_L$ give the endpoint slopes
$\beta_U'=\lambda_U$ and $\beta_L'=-\lambda_L$.
For the fractional upper endpoint at an interior feasible budget
$\varepsilon$, retain the positive-share condition on a neighborhood of
$\varepsilon$ and suppose all optimizers
at that budget have the same stratum share $d>0$. If the endpoint is
differentiable there, every optimal Charnes--Cooper budget multiplier
satisfies
\[
 \beta_U'(\varepsilon)=\frac{\lambda_{CC}}d=\lambda_{CC}\gamma^*.
\]
For the lower endpoint, apply this statement to the maximization with
numerator $-g$ and negate the derivative. Differentiability alone does
not justify this multiplier--scale product when the optimal stratum
share varies.

To verify the fractional claim, put $r=\beta_U(\varepsilon)$ and let
$(\phi,\lambda_{CC},r)$ be any optimal normalized dual solution.
Dual feasibility gives $A^\top\phi+\lambda_{CC}b+rh\geq g$;
complementary slackness for the positive scale $\gamma^*$ gives
$p^\top\phi+\varepsilon\lambda_{CC}=0$.
For any ratio optimizer $v_s$ at a nearby feasible budget $s$,
\[
 [\beta_U(s)-\beta_U(\varepsilon)]\,h^\top v_s
 =(g-rh)^\top v_s
 \leq\lambda_{CC}(s-\varepsilon).
\]
Differentiability implies continuity of $\beta_U$, so compactness implies
that every accumulation point of $v_s$ is optimal at $\varepsilon$.
The common-share condition therefore gives $h^\top v_s\to d$.
Dividing by $s-\varepsilon$ and taking limits from the two sides proves
$\beta_U'(\varepsilon)=\lambda_{CC}/d$.
A finite list of treatment response types without finite outcome
support is insufficient for this matrix formulation.

\begin{algorithm}[Finite-outcome primal--dual implementation]\label{alg:finite}
\leavevmode
\begin{enumerate}
\item Enumerate complete potential-outcome and treatment-response columns and construct the arm-by-treatment-by-outcome matrix $A$ and observed probabilities $p$.
\item Identify the \emph{one} violating-type indicator row $b$; for each scalar budget $\varepsilon$, check feasibility of $Av=p$, $b^\top v\le\varepsilon$, $v\ge0$.
\item For linear targets solve both ordinary primal LPs and their duals in Proposition~\ref{thm:finite_dual}. For a conditional effect with a uniformly positive stratum share, use the normalized Charnes--Cooper LP or the scalar-root linear objectives $g-\tau h$.
\item Check primal--dual gaps and all observed-cell equality residuals. When outcome support is continuous, use the exact observed-measure trimming reductions instead of treating a discretized LP as an exact population bound.
\end{enumerate}
\end{algorithm}
\section{Two-cell trimming for the empirical LATE illustration}\label{app:empirical_trimming}

This appendix states and proves the sharp two-cell trimming result used in
Section~\ref{sec:ae_empirical}. Instrument exogeneity, exclusion, and consistency are maintained as in
the potential-outcomes model of Appendix~\ref{sec:duality}.

Write $P_{zd}(H)=P(Y\in H,D=d\mid Z=z)$ for the finite measure on the
outcome space in cell $(z,d)$, and let
$\delta_Y=\E[Y\mid Z=1]-\E[Y\mid Z=0]$ and
$\delta_D=P(D=1\mid Z=1)-P(D=1\mid Z=0)>0$.
For a cell measure $P_{zd}$ and mass $0\le e\le P_{zd}(\mathcal Y)$, define
\begin{equation}\label{eq:late_cell_trim}
G_{zd}^+(e)=\sup_{0\le H\le P_{zd},\ H(\mathcal Y)=e}\int y\,dH(y),\qquad
G_{zd}^-(e)=\inf_{0\le H\le P_{zd},\ H(\mathcal Y)=e}\int y\,dH(y).
\end{equation}
The inequalities $0\le H\le P_{zd}$ refer to measures, not numerical
densities. The extrema select the upper or lower $e$ units of cell mass
according to the outcome, with fractional selection at ties. Thus the
infinite-dimensional selection over submeasures becomes an observed-outcome
quantile calculation.

\begin{proposition}[Sharp two-cell LATE trimming]\label{prop:late_trim}
Suppose $Y(0)$ and $Y(1)$ are integrable, $\delta_D>0$, and the two
observable measure inequalities
\begin{equation}\label{eq:late_measure_dominance}
P_{11}\ge P_{01},\qquad P_{00}\ge P_{10}
\end{equation}
hold on every measurable outcome set. Put
$e_{\max}=\min\{P(D=1\mid Z=0),P(D=0\mid Z=1)\}$.
At every exact defier share $0\le e\le e_{\max}$, the sharp LATE
endpoints are
\begin{equation}\label{eq:late_trim_formula}
\begin{split}
U(e)&=\frac{\delta_Y+G_{01}^+(e)-G_{10}^-(e)}{\delta_D+e},\\
L(e)&=\frac{\delta_Y+G_{01}^-(e)-G_{10}^+(e)}{\delta_D+e}.
\end{split}
\end{equation}
With an upper budget $Q(\mathcal F)\le\varepsilon$, the sharp bounds are
$\tau_U(\varepsilon)=\sup_{0\le e\le\min(\varepsilon,e_{\max})}U(e)$ and
$\tau_L(\varepsilon)=\inf_{0\le e\le\min(\varepsilon,e_{\max})}L(e)$.
Without \eqref{eq:late_measure_dominance}, the displayed expressions
need not be sharp for the joint observed distributions.
\end{proposition}

The proposition is a computational specialization of the latent-law
program, not a second definition of the model. The restrictions in
\eqref{eq:late_measure_dominance} ensure that the nondefier residual
measures remain nonnegative no matter which admissible tails are
assigned to defiers. They are stronger than the positive first stage
alone and can be checked directly from the observed cells. The sharp
bound under an upper budget envelopes the exact-share formulas; it need
not equal the formula evaluated at the maximum permitted share.

\begin{proof}
Fix $e$ and any law consistent with the observed cells. Let $H_1$
be the submeasure of $P_{01}$ generated by defiers' $Y(1)$, and $H_0$
the submeasure of $P_{10}$ generated by defiers' $Y(0)$. Both have mass
$e$. The reduced-form decomposition gives
$(\delta_D+e)\tau_c=\delta_Y+\int y\,dH_1-\int y\,dH_0$.
The definitions of $G_{01}^{\pm}$ and $G_{10}^{\pm}$ give the two
inequalities in \eqref{eq:late_trim_formula}.

For the converse, choose any $H_1\le P_{01}$ and $H_0\le P_{10}$ of
mass $e$. Assign these to the defiers, and assign $P_{01}-H_1$ to
always-takers' observed $Y(1)$ and $P_{10}-H_0$ to never-takers'
observed $Y(0)$. Assign the residuals
$P_{11}-P_{01}+H_1$ and $P_{00}-P_{10}+H_0$ to compliers'
$Y(1)$ and $Y(0)$, respectively. They are nonnegative by
\eqref{eq:late_measure_dominance}; their masses are $\delta_D+e$.
Couple the two potential-outcome marginals arbitrarily within each
response type and fill in the unobserved potential outcomes for always-
and never-takers. This produces a common latent law that satisfies
exogeneity, has defier share $e$, and generates every observed cell.
Choosing the two upper/lower extremal submeasures realizes both
endpoints. Mixtures attain all intermediate values. Finally, ranging
over feasible $e$ yields the upper-budget formulas. Quantile trimming
attains its extrema under integrability, including at atoms.
\end{proof}

\begin{thebibliography}{}

\bibitem[\protect\citeauthoryear{Altonji, Elder, and Taber}{Altonji et~al.}{2005}]{AltonjiElderTaber2005}
Altonji, J.~G., T.~E. Elder, and C.~R. Taber (2005).
\newblock Selection on observed and unobserved variables: Assessing the effectiveness of Catholic schools.
\newblock {\em Journal of Political Economy}~{\em 113}(1), 151--184.

\bibitem[\protect\citeauthoryear{Angrist and Evans}{Angrist and
  Evans}{1998}]{AngristEvans1998}
Angrist, J.~D. and W.~N. Evans (1998).
\newblock Children and their parents' labor supply: Evidence from exogenous
  variation in family size.
\newblock {\em American Economic Review\/}~{\em 88\/}(3), 450--477.

\bibitem[\protect\citeauthoryear{Armstrong, Kline, and Sun}{Armstrong et~al.}{2025}]{ArmstrongKlineSun2025}
Armstrong, T.~B., P.~Kline, and L.~Sun (2025).
\newblock Adapting to misspecification.
\newblock {\em Econometrica\/}~{\em 93\/}(6), 1981--2005.

\bibitem[\protect\citeauthoryear{Bai et~al.}{Bai et~al.}{2025}]{BaiEtAl2025}
Bai, Y., S.~Huang, S.~Moon, A.~Santos, A.~M. Shaikh, and E.~J. Vytlacil (2025).
\newblock Inference for treatment effects conditional on generalized principal strata using instrumental variables.
\newblock Working paper.

\bibitem[\protect\citeauthoryear{de~Chaisemartin}{de~Chaisemartin}{2017}]{dechaisemartin2017tolerating}
de~Chaisemartin, C. (2017).
\newblock Tolerating defiance? {L}ocal average treatment effects without
  monotonicity.
\newblock {\em Quantitative Economics\/}~{\em 8\/}(2), 367--396.

\bibitem[\protect\citeauthoryear{Diegert, Masten, and Poirier}{Diegert et~al.}{2026}]{DiegertMastenPoirier2026}
Diegert, P., M.~A. Masten, and A.~Poirier (2026).
\newblock Assessing omitted variable bias when the controls are endogenous.
\newblock Working paper, arXiv:2206.02303v6, February 4.

\bibitem[\protect\citeauthoryear{Lee}{Lee}{2009}]{Lee2009}
Lee, D.~S. (2009).
\newblock Training, wages, and sample selection: Estimating sharp bounds on treatment effects.
\newblock {\em Review of Economic Studies\/}~{\em 76\/}(3), 1071--1102.

\bibitem[\protect\citeauthoryear{Lehmann and Casella}{Lehmann and Casella}{1998}]{LehmannCasella1998}
Lehmann, E.~L. and G.~Casella (1998).
\newblock {\em Theory of Point Estimation}, second edition.
\newblock Springer.

\bibitem[\protect\citeauthoryear{Manski}{Manski}{1990}]{manski1990}
Manski, C.~F. (1990).
\newblock Nonparametric bounds on treatment effects.
\newblock {\em American Economic Review\/}~{\em 80\/}(2), 319--323.

\bibitem[\protect\citeauthoryear{Manski}{Manski}{2004}]{Manski2004}
Manski, C.~F. (2004).
\newblock Statistical treatment rules for heterogeneous populations.
\newblock {\em Econometrica\/}~{\em 72}, 1221--1246.

\bibitem[\protect\citeauthoryear{Manski}{Manski}{2007}]{manski2007identification}
Manski, C.~F. (2007).
\newblock {\em Identification for Prediction and Decision}.
\newblock Cambridge, MA: Harvard University Press.

\bibitem[\protect\citeauthoryear{Manski and Nagin}{Manski and
  Nagin}{1998}]{ManskiNagin1998}
Manski, C.~F. and D.~S. Nagin (1998).
\newblock Bounding disagreements about treatment effects: A case study of
  sentencing and recidivism.
\newblock {\em Sociological Methodology\/}~{\em 28\/}(1), 99--137.

\bibitem[\protect\citeauthoryear{Manski and Pepper}{Manski and
  Pepper}{2000}]{ManskiPepper2000}
Manski, C.~F. and J.~V. Pepper (2000).
\newblock Monotone instrumental variables: With an application to the returns
  to schooling.
\newblock {\em Econometrica\/}~{\em 68\/}(4), 997--1010.

\bibitem[\protect\citeauthoryear{Masten and Poirier}{Masten and Poirier}{2018}]{MastenPoirier2018}
Masten, M.~A. and A.~Poirier (2018).
\newblock Identification of treatment effects under conditional partial independence.
\newblock {\em Econometrica\/}~{\em 86\/}(1), 317--351.

\bibitem[\protect\citeauthoryear{Navjeevan, Pinto, and Santos}{Navjeevan et~al.}{2023}]{NavjeevanPintoSantos2023}
Navjeevan, M., R.~Pinto, and A.~Santos (2023).
\newblock Identification and estimation in a class of potential outcomes models.
\newblock Working paper.

\bibitem[\protect\citeauthoryear{Oster}{Oster}{2019}]{Oster2019}
Oster, E. (2019).
\newblock Unobservable selection and coefficient stability: Theory and evidence.
\newblock {\em Journal of Business \& Economic Statistics}~{\em 37}(2), 187--204.

\bibitem[\protect\citeauthoryear{Rosenzweig and Wolpin}{Rosenzweig and
  Wolpin}{2000}]{rosenzweig2000natural}
Rosenzweig, M.~R. and K.~I. Wolpin (2000).
\newblock Natural ``natural experiments'' in economics.
\newblock {\em Journal of Economic Literature\/}~{\em 38\/}(4), 827--874.

\bibitem[\protect\citeauthoryear{Savage}{Savage}{1951}]{Savage1951}
Savage, L.~J. (1951).
\newblock The theory of statistical decision.
\newblock {\em Journal of the American Statistical Association\/}~{\em
  46\/}(253), 55--67.

\bibitem[\protect\citeauthoryear{Song}{Song}{2014}]{Song2014}
Song, K. (2014).
\newblock Point decisions for interval-identified parameters.
\newblock {\em Econometric Theory\/}~{\em 30\/}(2), 334--356.

\bibitem[\protect\citeauthoryear{Stoye}{Stoye}{2009a}]{Stoye2009}
Stoye, J. (2009a).
\newblock Minimax regret treatment choice with finite samples.
\newblock {\em Journal of Econometrics\/}~{\em 151}, 70--81.

\bibitem[\protect\citeauthoryear{Stoye}{Stoye}{2009b}]{Stoye2009Offenders}
Stoye, J. (2009b).
\newblock Partial identification and robust treatment choice: An application to young offenders.
\newblock {\em Journal of Statistical Theory and Practice\/}~{\em 3\/}(1), 239--254.

\bibitem[\protect\citeauthoryear{Stoye}{Stoye}{2012}]{Stoye2012}
Stoye, J. (2012).
\newblock Minimax regret treatment choice with covariates or with limited validity of experiments.
\newblock {\em Journal of Econometrics\/}~{\em 166\/}(1), 138--156.

\end{thebibliography}
\end{document}